\documentclass[journal=jctcce,manuscript=article,layout=twocolumn]{achemso}

\usepackage{graphicx}
\usepackage{array}
\usepackage{hyperref}
\hypersetup{hidelinks}
\usepackage{xr}
\usepackage{amsmath}
\usepackage{amssymb}
\usepackage{dblfloatfix}
\usepackage{placeins}
\usepackage{xurl}
\usepackage{xcolor}

\makeatletter
\renewenvironment{suppinfo}{%
  \par\vspace{\baselineskip}%
  \noindent{\normalsize\bfseries\suppinfoname}\par\nobreak
  \vspace{0.5\baselineskip}\@afterheading
}{%
  \par\vspace{\baselineskip}%
}
\makeatother

\makeatletter
\let\XR@savedbibcite\bibcite
\let\bibcite\@gobbletwo
\let\bibcite\XR@savedbibcite
\makeatother

\title{Periodic Spin-Adapted Time-Dependent Density Functional Theory for Excited States of Open-Shell Point Defects}
\author{Longfei Chang}
\affiliation{Key Laboratory of Theoretical and Computational Photochemistry, Ministry of Education, College of Chemistry, Beijing Normal University, Beijing 100875, China}
\alsoaffiliation{Institute for Advanced Study, Beijing Normal University, Beijing, 100875, China}
\author{Yuqi Wang}
\affiliation{Key Laboratory of Theoretical and Computational Photochemistry, Ministry of Education, College of Chemistry, Beijing Normal University, Beijing 100875, China}
\alsoaffiliation{Institute for Advanced Study, Beijing Normal University, Beijing, 100875, China}
\author{Zhendong Li}\email{zhendongli@bnu.edu.cn}
\affiliation{Key Laboratory of Theoretical and Computational Photochemistry, Ministry of Education, College of Chemistry, Beijing Normal University, Beijing 100875, China}
\alsoaffiliation{Institute for Advanced Study, Beijing Normal University, Beijing, 100875, China}
\author{Wei-Hai Fang}
\affiliation{Key Laboratory of Theoretical and Computational Photochemistry, Ministry of Education, College of Chemistry, Beijing Normal University, Beijing 100875, China}
\alsoaffiliation{Institute for Advanced Study, Beijing Normal University, Beijing, 100875, China}
\begin{document}

\begin{abstract}
Optically addressable point defects in wide-band-gap solids are promising spin
qubits whose optical cycles involve low-lying excited states of well-defined
spin and symmetry. Spin-adapted open-shell time-dependent density functional
theory (X-TDDFT) delivers such states for atoms and molecules, but it has not
been extended to localized excitations in periodic solids. We extend the
spin-adapted Tamm--Dancoff approximation, X(SF)-TDA, to $\Gamma$-point periodic
supercells, with the spin-adaptation corrections implemented under periodic
boundary conditions and a multicollinear exchange--correlation kernel in the
spin-flip sector. The correction enforces the target total-spin symmetry while
retaining the Tamm--Dancoff structure, requires no additional treatment of the
Coulomb divergence, and avoids embedded active spaces and cluster termination.
We compute vertical excitation energies for $\mathrm{NV}^{-}$ and
$\mathrm{SiV}^{0}$ in diamond, the neutral $kk$ divacancy and
$\mathrm{Cr}^{4+}$ in 4H-SiC, and $\mathrm{Fe}_{\mathrm{Al}}$ in AlN,
extrapolating to the dilute limit where needed. Spin adaptation removes spin
contamination from the excited-state wave functions, restoring the target
total-spin symmetry and yielding corresponding corrections to vertical
excitation energies. The resulting spin-adapted states provide a starting point
for calculations of excited-state relaxation, spin--orbit coupling, intersystem
crossing, and nonadiabatic dynamics, which are essential for understanding the
optical cycles of defect-based spin qubits.
\end{abstract}

\maketitle

\section{Introduction}

Optically addressable point defects in wide-band-gap solids host localized
electronic states that interact with the surrounding crystalline environment.
Their spins can be optically initialized and read out and can exhibit long
coherence times, making these systems promising for quantum information
processing and nanoscale
sensing\cite{Taylor2008Magnetometer,Doherty2013Review,Dreyer2018Review}. In 4H
silicon carbide, individual electron spins bound to neutral divacancies can be
isolated and coherently controlled, with ensemble Hahn-echo spin coherence times
exceeding 1~ms\cite{Christle2015SiC}. Understanding these optical spin
processes requires characterizing the electronic states involved in optical
transitions and spin-dependent nonradiative
pathways\cite{goldman2015phonon,jin2025intersystem}. In particular, accurate
excitation energies and state orderings, together with the spin and symmetry
properties of the relevant states, are important for understanding optical
spectra and identifying bright and dark
states\cite{bockstedte2018ab,jin2023excited}.

Accurately predicting these excited states remains challenging because of
electron correlation and the influence of the extended crystalline environment.
Defects such as vacancies and transition-metal impurities can exhibit low-lying
electronic states with significant multiconfigurational
character\cite{bockstedte2018ab,otis2025strongly}. Periodic supercell
calculations provide a natural description of the crystalline environment, but
sufficiently large supercells are needed to suppress interactions between
periodic images and approach the dilute-defect
limit\cite{jin2023excited,li2024accurate}. Applying high-level correlated
wave-function methods to such systems can be computationally
demanding\cite{li2024accurate}.
Finite-cluster models offer an alternative that facilitates the use of methods
such as equation-of-motion coupled-cluster
theory\cite{Lutz2018EOMCC}, but their predictions require convergence with
respect to cluster size\cite{benedek2025accurate} and can be sensitive to
surface termination\cite{jin2023excited}. These considerations motivate
computational approaches that can describe defect excited states and their spin
multiplicities while retaining the essential effects of the crystalline
environment at manageable computational cost.

Among first-principles methods for periodic point-defect supercells,
constrained-occupation density functional theory---commonly referred to as
$\Delta$SCF\cite{Jones1989,Gali2009}---is one of the most widely used
approaches, targeting excited states by constraining the occupations of
localized defect orbitals\cite{Dreyer2018Review,jin2023excited,Gali2023Review}.
Because its computational cost is comparable to that of ground-state DFT and
analytical nuclear forces are readily available, $\Delta$SCF scales routinely to
large periodic supercells and has been extensively applied to excited-state
geometry relaxations, zero-phonon lines, and vibrationally resolved
photoluminescence
spectra\cite{Gali2009,Alkauskas2014,jin2021photoluminescence,jin2023excited}.
However, because conventional single-determinant $\Delta$SCF represents an
excited state by a single Kohn--Sham Slater determinant, it is primarily suited
to states well approximated by a single electronic configuration and is prone to
self-consistent-field convergence difficulties for (near-)degenerate excited
states\cite{jin2023excited}. In particular, it cannot directly describe
inherently multiconfigurational open-shell low-spin states without additional
multiplet or spin-contamination
corrections\cite{Dreyer2018Review,Gali2023Review}.

Several many-body and embedding approaches have been applied to defect
excitations. The $GW$--Bethe--Salpeter equation ($GW$--BSE) and quantum Monte
Carlo methods treat electron correlation beyond conventional density
functional theory\cite{ma2010excited,kleiner2025quantum}. Quantum embedding
methods instead focus the correlated calculation on a selected subspace while
incorporating the effects of its environment: effective-Hamiltonian approaches
based on the constrained random phase approximation (cRPA) screen the
interactions within that subspace, which can then be treated using
configuration interaction\cite{bockstedte2018ab,Muechler2022}, or screened
configuration interaction methods\cite{Pfaffle2021}. Quantum defect embedding
theory (QDET) provides an alternative effective-Hamiltonian framework for
describing correlated defect states and their coupling to the surrounding
electronic environment\cite{ma2021quantum,sheng2022green,chen2025advances}.
Density matrix embedding theory (DMET) instead constructs fragment and bath
orbitals for a correlated impurity
calculation\cite{mitra2021excited,haldar2023local}. For all of these
approaches, the accuracy and computational cost depend on the treatment of
electron correlation, the construction of effective interactions, and the
convergence of the selected
subspace\cite{sheng2022green,haldar2023local,otis2025strongly,kleiner2025quantum}.
The particle--particle random phase approximation (ppRPA) provides another
route to excitation energies, based on two-electron addition or removal
relative to an $(N\pm2)$-electron reference, which for the defect systems
studied so far can be chosen to be closed-shell and obtained from
spin-restricted density functional
theory\cite{li2024accurate,Li2024ppRPA}. Excitation energies of the
$N$-electron system are then obtained from two-electron addition or removal
energies with respect to the $(N-2)$- or $(N+2)$-electron
reference\cite{li2024accurate,Li2024ppRPA}. This closed-shell construction
avoids spin contamination in the reference
state\cite{li2024accurate,Li2024ppRPA} and provides an alternative to
calculations based on open-shell $N$-electron references.

Time-dependent density functional theory (TDDFT) offers a computationally
accessible approach to excitation energies in large periodic defect
models\cite{jin2023excited}. Spin-flip TDDFT accesses low-spin states from a
high-spin reference\cite{Shao2003SFTDDFT}, including states with substantial
multiconfigurational character relative to conventional single-reference
descriptions\cite{otis2025strongly}. However, its accuracy depends on the
approximate exchange-correlation functional\cite{jin2023excited,otis2025strongly},
and conventional unrestricted spin-flip formulations are prone to excited-state
spin contamination because their single-excitation space is generally
incomplete with respect to total-spin symmetry, so the resulting excited states
need not be eigenstates of $\hat
S^2$\cite{Li2011STDDFFII,Li2012SFTDDFT,otis2025strongly,Zhao2026XSFTDA}.
Spin-adapted open-shell TDDFT provides a framework for constructing excited
states with well-defined total-spin symmetry using spin-tensor excitation
operators\cite{Li2010SRPA,Li2011STDDFFII}; X-TDDFT incorporates a spin-adapted
RPA correction into the response formulation\cite{Li2011XTDDFT}. Within the
Tamm--Dancoff approximation (TDA), X-TDA describes spin-conserving excitations,
while XSF-TDA incorporates a tensor configuration interaction singles
correction for spin-flip-down excitations using restricted open-shell
Kohn--Sham orbitals\cite{Zhao2026XSFTDA}. Previous applications have focused on
atoms and molecules\cite{Li2011XTDDFT,Zhao2026XSFTDA}; their applicability to
localized excitations in periodic solids, and the effects of spin adaptation,
the functional, and supercell size, remain to be investigated.

Here, we extend X(SF)-TDA to $\Gamma$-point periodic supercells by implementing
the established spin-adaptation corrections under periodic boundary conditions
and employing the multicollinear (MCOL) exchange--correlation
kernel\cite{Pu2023NoncollinearDFT,Li2023Multicollinear} in the spin-flip sector. We first benchmark
hydrogen-terminated $\mathrm{NV}^{-}$ clusters and then investigate
$\mathrm{NV}^{-}$ and $\mathrm{SiV}^{0}$ in diamond, the neutral $kk$ divacancy
($kk$--$\mathrm{VV}^{0}$) and the chromium $\mathrm{Cr}^{4+}$ impurity in
4H-SiC, and $\mathrm{Fe}_{\mathrm{Al}}$ in
AlN\cite{benedek2025accurate,ma2020quantum,otis2025strongly}. Comparisons with
unrestricted TDA, correlated reference calculations, and experimental data
assess the effects of spin adaptation for excitations from triplet and sextet
references. By working directly with periodic supercells, the method avoids the
need for an embedded active space or finite-cluster surface termination. Its
spin-adapted response space is constructed to preserve the target total-spin
symmetry while retaining the computational framework of TDA, providing a
unified treatment of spin-conserving and spin-flip excitations. Our results
show that spin adaptation improves agreement with reference excitation energies
for several low-spin states, although the improvement is not universal.

\section{Theory}

The following convention for labeling molecular orbitals is used throughout this work:
$\{i,j,k,l,\cdots\}$ denote doubly occupied orbitals,
$\{t,u,v,w,\cdots\}$ singly occupied orbitals,
$\{a,b,c,d,\cdots\}$ unoccupied orbitals, and
$\{p,q,r,s,\cdots\}$ general orbitals. Greek indices, such as
$\alpha$ and $\beta$, denote spin. The notation $\bar p$ refers to the
$\beta$ spin-orbital associated with the spatial orbital $p$, whereas
$p$ without a bar denotes the corresponding $\alpha$ spin-orbital.

For a high-spin open-shell reference, the orbitals are classified into
closed-shell (C), open-shell (O), and virtual-shell (V) spaces. For example,
CV($\alpha\beta$) denotes an unrestricted spin-flip excitation from an
$\alpha$ closed-shell orbital to a $\beta$ virtual orbital. In the
spin-adapted formulation based on restricted orbitals, CV(0) and CV(1)
denote the C--V singlet-coupled and triplet-coupled single excitations,
respectively. The corresponding spin-tensor excitation operators are
\begin{align}
    S_{ai}^{\dagger}(0,0)
    &=
    \frac{1}{\sqrt{2}}
    \left(
    a_{\alpha}^{\dagger} i_{\alpha}
    +
    a_{\beta}^{\dagger} i_{\beta}
    \right),
    \label{eq:S00}
    \\
    T_{ai}^{\dagger}(1,-1)
    &=
    a_{\beta}^{\dagger} i_{\alpha},
    \label{eq:T1m1}
    \\
    T_{ai}^{\dagger}(1,0)
    &=
    \frac{1}{\sqrt{2}}
    \left(
    a_{\alpha}^{\dagger} i_{\alpha}
    -
    a_{\beta}^{\dagger} i_{\beta}
    \right),
    \label{eq:T10}
    \\
    T_{ai}^{\dagger}(1,1)
    &=
    -a_{\alpha}^{\dagger} i_{\beta}.
    \label{eq:T11}
\end{align}

\subsection{Time-Dependent Density Functional Theory}

Within the adiabatic linear-response formulation, excitation energies are
obtained from the TDDFT pseudo-eigenvalue equation\cite{Runge1984TDDFT,Casida1995TDDFT,Li2012SFTDDFT}
\begin{align}
    \begin{bmatrix}
        \mathbf A & \mathbf B \\
        \mathbf B & \mathbf A
    \end{bmatrix}
    \begin{bmatrix}
        \mathbf X\\
        \mathbf Y
    \end{bmatrix}
    =
    \omega
    \begin{bmatrix}
        \mathbf I & \mathbf 0 \\
        \mathbf 0 & -\mathbf I
    \end{bmatrix}
    \begin{bmatrix}
        \mathbf X\\
        \mathbf Y
    \end{bmatrix}.
    \label{eq:TDDFT}
\end{align}
For a UKS reference, the TDDFT response matrices are defined as
\begin{align}
    [\mathbf A^{\sigma\tau,\sigma'\tau'}]_{pq,rs}
    &=
    \delta_{\sigma\sigma'}\delta_{\tau\tau'}
    \left(
    \delta_{qs}F_{pr}^{\sigma}
    -
    \delta_{pr}F_{sq}^{\tau}
    \right)\nonumber\\
    &+
    [\mathbf K^{\sigma\tau,\sigma'\tau'}]_{pq,rs},
    \label{eq:A}
    \\
    [\mathbf B^{\sigma\tau,\sigma'\tau'}]_{pq,rs}
    &=
    [\mathbf K^{\sigma\tau,\tau'\sigma'}]_{pq,sr}.
    \label{eq:B}
\end{align}
The Kohn--Sham matrix elements are written as
\begin{align}
    F_{pq}^{\sigma}
    &=
    h_{pq}^{\sigma}
    +
    \sum_{\sigma'}\sum_{o\in \mathrm{occ}_{\sigma'}}
    (p_{\sigma}q_{\sigma}|o_{\sigma'}o_{\sigma'})\nonumber\\
    &+
    (p_{\sigma}|v_{\mathrm{XC}}^{\sigma}|q_{\sigma})
    -
    c_X
    \sum_{\sigma'}\sum_{o\in \mathrm{occ}_{\sigma'}}
    (p_{\sigma}o_{\sigma'}|o_{\sigma'}q_{\sigma}),
    \label{eq:Fock_mat}
\end{align}
where Mulliken notation is used for two-electron integrals,
$v_{\mathrm{XC}}^{\sigma}$ is the spin-dependent exchange--correlation
potential, and $c_X$ is the fraction of global Hartree--Fock exchange in the
chosen hybrid functional.

The coupling matrix in Eq.~\eqref{eq:A} is
\begin{align}
    [\mathbf K^{\sigma\tau,\sigma'\tau'}]_{pq,rs}
    &=
    (p_{\sigma}q_{\tau}|s_{\tau'}r_{\sigma'})
    +
    [\mathbf K_{\mathrm{XC}}^{\sigma\tau,\sigma'\tau'}]_{pq,rs}\nonumber\\
    &-
    c_X
    (p_{\sigma}r_{\sigma'}|s_{\tau'}q_{\tau}),
    \label{eq:K_general}\\
    \intertext{where the second term is the pure density-functional contribution
    to the response kernel. For spin-conserving excitations, the adiabatic XC
    kernel is}
    [\mathbf K_{\mathrm{XC}}^{\sigma\sigma,\tau\tau}]_{pq,rs}
    &=
    \iint\,
    \mathrm{d}\mathbf{r}
    \mathrm{d}\mathbf{r}'
    \psi_{p\sigma}(\mathbf r)
    \psi_{q\sigma}(\mathbf r)\nonumber\\
    &\times\left.
    \frac{
    \delta v_{\mathrm{XC}}^{\sigma}(\mathbf r)
    }{
    \delta \rho_{\tau}(\mathbf r')
    }
    \right|_{\rho_0}
    \psi_{s\tau}(\mathbf r')
    \psi_{r\tau}(\mathbf r')
    .
    \label{eq:KXC_spin_conserving}
\end{align}
The kernel of Eq.~\eqref{eq:KXC_spin_conserving} describes the longitudinal
density response of the two spin channels, whereas spin-flip
excitations\cite{Shao2003SFTDDFT} involve the transverse spin response. When the
response is described with collinear spin variables only, the density-functional
part of the spin-flip kernel vanishes, so that the spin-flip coupling is provided
mainly by the exact-exchange contribution; a noncollinear kernel is therefore
required\cite{Wang2004Noncollinear,Li2012SFTDDFT}. The noncollinear XC kernel
takes the form
\begin{align}
    [\mathbf K_{\mathrm{XC}}^{\sigma\bar\sigma,\sigma\bar\sigma}]_{pq,rs}
    &=
    \int\, \mathrm{d}\mathbf{r}
    \psi_{p\sigma}(\mathbf r)
    \psi_{q\bar\sigma}(\mathbf r)\nonumber\\
    &\times f_{\mathrm{XC}}^{\sigma\bar\sigma}(\mathbf r)
    \psi_{s\bar\sigma}(\mathbf r)
    \psi_{r\sigma}(\mathbf r),
    \label{eq:KXC_spin_flip}
\end{align}
with
\begin{align}
    f_{\mathrm{XC}}^{\sigma\bar\sigma}(\mathbf r)
    =
    \left.
    \frac{
    v_{\mathrm{XC}}^{\sigma}(\mathbf r)
    -
    v_{\mathrm{XC}}^{\bar\sigma}(\mathbf r)
    }{
    \rho_{\sigma}(\mathbf r)
    -
    \rho_{\bar\sigma}(\mathbf r)
    }
    \right|_{(\rho_0, \nabla \rho_0)},
    \quad
    \bar\sigma\neq\sigma .
    \label{eq:fxc_spin_flip}
\end{align}
For GGA and hybrid functionals, the direct use of the full noncollinear kernel
can lead to numerical instabilities at grid points where
$\rho_{\alpha}(\mathbf r)\approx\rho_{\beta}(\mathbf r)$ but
$\nabla\rho_{\alpha}(\mathbf r)\neq\nabla\rho_{\beta}(\mathbf r)$.
The ALDA0 approximation avoids this instability by neglecting the
density-gradient dependence in the spin-flip XC kernel\cite{Li2012SFTDDFT},
i.e., by evaluating Eq.~\eqref{eq:fxc_spin_flip} with
$\nabla\rho_{\alpha}=\nabla\rho_{\beta}=0$.

An alternative that avoids this instability while retaining density-gradient
contributions is the multicollinear (MCOL)
kernel\cite{Pu2023NoncollinearDFT,Li2023Multicollinear}. The multicollinear
approach extends a collinear XC functional to the noncollinear spin-density
case while preserving the correct collinear limit and well-defined functional
derivatives. In this formulation, the spin-flip XC response is associated with
the transverse magnetization response,
\begin{align}
    [\mathbf K_{\mathrm{XC}}^{\sigma\bar\sigma,\sigma\bar\sigma}]_{pq,rs}
    &=
    2
    \iint \mathrm{d}\mathbf{r}\,\mathrm{d}\mathbf{r}'\,
    \psi_{p\sigma}(\mathbf r)
    \psi_{q\bar\sigma}(\mathbf r)\nonumber\\
    &\quad\times\left.\frac{
    \delta^2 E_{\mathrm{XC}}^{\mathrm{MCOL}}
    }{
    \delta m_x(\mathbf r)\delta m_x(\mathbf r')
    }\right|_{\mathbf m=(0,0,m_z)}\nonumber\\
    &\quad\times
    \psi_{s\bar\sigma}(\mathbf r')
    \psi_{r\sigma}(\mathbf r'),
    \label{eq:multicollinear_kernel}
\end{align}
where $m_z=\rho_{\alpha}-\rho_{\beta}$ and
$|\mathbf m|=|\rho_{\alpha}-\rho_{\beta}|$ (for GGA and meta-GGA functionals,
the functional derivative includes the corresponding density-gradient
contributions). This kernel gives a nonzero density-functional contribution to spin-flip
excitations, including the case of pure density functionals, and incorporates
density-gradient contributions in a consistent manner for GGA and hybrid
functionals. All spin-flip calculations reported in the present work employ the MCOL kernel.

\subsection{Spin-Adapted TDDFT}

For high-spin open-shell systems, unrestricted TDDFT and spin-flip TDDFT may
generate spin-contaminated excited states because the single-excitation manifold
is not, in general, spin complete. Spin-adapted
TDDFT restores the proper spin symmetry by constructing the response space in
a spin-tensor basis rather than in a spin-orbital basis\cite{Li2010SRPA,Li2011STDDFFII,Li2011XTDDFT}.

A useful way to understand the spin-adapted formulation is to view it as a
spin-adapted random-phase approximation (S-RPA) correction to the TDDFT
response matrix\cite{Li2010SRPA}. In the exact wave-function limit, the different $M_S$
components of the same spin multiplet must be degenerate. 
The spin-degeneracy condition is automatically satisfied in S-RPA through the
Wigner--Eckart theorem, whereas approximate exchange-correlation functionals
generally do not fulfill this condition when the S-RPA equations are translated
directly into S-TDDFT. X-TDDFT therefore separates the spin-averaged TDDFT
description from the spin-adaptation correction\cite{Li2011XTDDFT, Zhao2026XSFTDA}:
\begin{align}
    &\mathbf M^{\mathrm{XTDDFT}}(S_i)\nonumber\\
    =&
    \mathbf M^{\mathrm{TDDFT}}(S_i\rightarrow\infty)+
    \Delta \mathbf M^{\mathrm{S\text{-}RPA}}(S_i),
    \label{eq:XTDDFT_general}
\end{align}
where $\mathbf M = \mathbf A,\mathbf B$,
\begin{align}
    &\Delta \mathbf M^{\mathrm{S\text{-}RPA}}(S_i)\nonumber\\
    =&
    \mathbf M^{\mathrm{S\text{-}RPA}}(S_i)
    -
    \mathbf M^{\mathrm{S\text{-}RPA}}(S_i\rightarrow\infty).
    \label{eq:SRPA_correction}
\end{align}
Here $S_i$ is the spin of the reference state. The first term provides a TDDFT description of the averaged excitation energies, while the second term accounts for the spin-dependent multiplet splitting in an
S-RPA form that satisfies the spin-degeneracy condition. The same construction underlies both spin channels: it is the S-RPA correction of X-TDA for spin-conserving excitations and is realized by the tensor-CIS correction for spin-flip-down excitations\cite{Zhao2026XSFTDA}. Equations~\eqref{eq:XTDDFT_general} and~\eqref{eq:SRPA_correction} are Eqs.~(26) and~(27) of Ref.~\citenum{Li2011XTDDFT}, respectively.

In this work, we employ the Tamm--Dancoff approximation (TDA)\cite{Dancoff1950TDA,Hirata1999TDA}, in which the
de-excitation block $\mathbf B$ is neglected. The TDDFT pseudo-eigenvalue
problem in Eq.~\eqref{eq:TDDFT} is then reduced to
\begin{align}
    \mathbf A \mathbf X_{\lambda}
    =
    \omega_{\lambda}\mathbf X_{\lambda}.
    \label{eq:TDA}
\end{align}
The TDA form is computationally simpler and avoids possible instabilities
associated with the coupling between excitation and de-excitation amplitudes.
For spin-flip-down excitations from a high-spin restricted open-shell
Kohn--Sham reference, the spin-adapted TDA response equation is written as
\begin{align}
    \widetilde{\mathbf A}^{\mathrm{XSF\text{-}TDA}}
    \widetilde{\mathbf X}_{\lambda}
    =
    \omega_{\lambda}
    \widetilde{\mathbf X}_{\lambda},
    \label{eq:XSFTDA}
\end{align}
with
\begin{align}
    &\widetilde{\mathbf A}^{\mathrm{XSF\text{-}TDA}}\nonumber\\
    &\quad=
    \mathbf V^{\dagger}
    \left[
    \mathbf A^{\mathrm{SF\text{-}TDA}}
    +
    g_X(c_X)\Delta\mathbf A^{\mathrm{TCIS}}(S_i)
    \right]
    \mathbf V .
    \label{eq:XSFTDA_matrix}
\end{align}
Here $\mathbf A^{\mathrm{SF\text{-}TDA}}$ is the unrestricted spin-flip TDA
matrix, $\Delta\mathbf A^{\mathrm{TCIS}}(S_i)$ is the spin-flip-down realization
of the same spin-adapted S-RPA correction, constructed from tensor configuration
interaction singles (TCIS), and $\mathbf V$ is a rectangular column-orthonormal
transformation matrix whose columns span the nonredundant subspace orthogonal to
$\hat S_-|\Phi_0\rangle$ (removing the redundant open-shell spin-lowering
direction), so that $\mathbf V^{\dagger}[\cdots]\mathbf V$ restricts the
response matrix to this subspace, while spin adaptation of the remaining
configurations is enforced by the spin-tensor basis and
$\Delta\mathbf A^{\mathrm{TCIS}}$\cite{1979Spin}; its construction is specified by Eq.~(18) and Table~1 of Ref.~\citenum{Zhao2026XSFTDA}. For the
spin-flip-down case considered here, the target spin is $S_f=S_i-1$. This equation and the explicit matrix elements of $\Delta\mathbf A^{\mathrm{TCIS}}$ are given in Eqs.~(19), (21), and~(22) and in Table~3 of Ref.~\citenum{Zhao2026XSFTDA}.

The spin-flip-down correction is defined by the analogous difference
\begin{equation}
    \Delta\mathbf A^{\mathrm{TCIS}}(S_i)
    =
    \mathbf A(S_i)-\mathbf A^{\mathrm{SF\text{-}CIS}},
    \label{eq:TCIS_correction}
\end{equation}
where $\mathbf A(S_i)$ is the spin-adapted TCIS matrix for a reference of spin $S_i$ and $\mathbf A^{\mathrm{SF\text{-}CIS}}$ is the conventional spin-flip CIS matrix reached in the formal $S_i\to\infty$ limit of the matrix elements, i.e., the wave-function-level limit in which the spin-adaptation correction vanishes. The spin-flip TDA matrix $\mathbf A^{\mathrm{SF\text{-}TDA}}$, which contains the approximate exchange-correlation kernel and the exact-exchange fraction, is the base matrix to which the correction is added in Eq.~\eqref{eq:XSFTDA_matrix}.

The two spin channels differ in the correction matrix and in how the
spin-adapted basis is reached. In X-TDA the correction is added directly in the
spin-tensor basis, without an additional projection,
\begin{equation}
    \mathbf A^{\mathrm{X\text{-}TDA}}
    =
    \mathbf A^{\mathrm{TDA}}
    +
    \Delta\mathbf A^{\mathrm{S\text{-}RPA}}(S_i),
    \label{eq:XTD_A}
\end{equation}
whereas in XSF-TDA the spin-orbital spin-flip manifold is projected onto the
target spin space, Eq.~\eqref{eq:XSFTDA_matrix}. The explicit block structure of $\Delta\mathbf A^{\mathrm{S\text{-}RPA}}$ is given in Table~II of Ref.~\citenum{Li2011XTDDFT}.

A practical issue in spin-adapted TDDFT is the double counting of correlation,
which the two realizations of the spin-adapted S-RPA correction suppress
differently. In X-TDA, the couplings between the C-O (or O-V) and C-V excitations are
already contained in $\mathbf M^{\mathrm{S\text{-}RPA}}(S_i\rightarrow\infty)$,
so the corresponding blocks are removed\cite{Li2011XTDDFT},
\begin{equation}
\begin{aligned}
    [\Delta\mathbf A^{\mathrm{S\text{-}RPA}}]_{\mathrm{CO}(0),\mathrm{CV}(1)} &= \mathbf 0,\\
    [\Delta\mathbf A^{\mathrm{S\text{-}RPA}}]_{\mathrm{OV}(0),\mathrm{CV}(1)} &= \mathbf 0,
\end{aligned}
\end{equation}
together with the corresponding transpose blocks; this retains the S-RPA
correction needed for the C--V multiplet splitting. XSF-TDA instead uses a
functional-dependent factor $g_X(c_X)$ multiplying the spin-adaptation
correction in Eq.~\eqref{eq:XSFTDA_matrix}\cite{Zhao2026XSFTDA,Zhao2026MCOL},
\begin{equation}
    0 \leq g_X(c_X) \leq 1 , \label{eq:gX_condition}
\end{equation}
with $g_X(1)=1$ in the Hartree--Fock limit and a reduced $g_X(c_X)$ for $c_X<1$.
For the MCOL kernel used in this work, we adopt the calibrated scaling
relation\cite{Zhao2026MCOL}
\begin{equation}
    g_X^{\mathrm{MCOL}}(c_X) = 4(c_X - 0.5)^2 (0.3 + 0.7 c_X),
    \label{eq:gX_MCOL}
\end{equation}
which yields $g_X^{\mathrm{MCOL}}=0.1584$ for B3LYP ($c_X=0.20$) and
$g_X^{\mathrm{MCOL}}=0.11875$ for PBE0 ($c_X=0.25$).

\subsection{$\Gamma$-point periodic X(SF)-TDA}

In this work, we formulate periodic X(SF)-TDA at the $\Gamma$ point of a
periodic supercell, which is appropriate for localized excitations of point
defects in large supercells where finite-size effects can be assessed by
supercell-size extrapolation. Within the $\Gamma$-point crystalline-orbital
basis, the excitation manifold retains the same algebraic and spin-block
structure as in the molecular formulation (Eqs.~\eqref{eq:A}
and~\eqref{eq:K_general}), with all matrix elements evaluated under periodic
boundary conditions. Accordingly, the $\Gamma$-point Kohn--Sham matrix
$F^{\sigma}_{pq;\Gamma}$ and coupling matrix
$[\mathbf K^{\sigma\tau,\sigma'\tau'}_{\Gamma}]_{pq,rs}$ play the same roles
as in Eqs.~\eqref{eq:A}, \eqref{eq:Fock_mat}, and~\eqref{eq:K_general},
incorporating the periodic Coulomb, exact-exchange, and exchange--correlation
response contributions. The spin-adapted TDA matrices of Eqs.~\eqref{eq:XTD_A}
and~\eqref{eq:XSFTDA_matrix} retain their respective molecular C/O/V block
constructions, with the rectangular transformation matrix $\mathbf V$ applied
in the XSF-TDA channel.

The exact-exchange contribution is evaluated with the same exchange-divergence
convention as the underlying periodic Kohn--Sham calculation. For the Ewald
treatment used here, the $\Gamma$-point exchange response contains the
corresponding Madelung correction\cite{Paier2005PBEPlaneWave,Broqvist2009Singularity},
\begin{align}
    \mathbf K_{\Gamma}^{X,\mathrm{Ewald}}[\mathbf D]
    =
    \mathbf K_{\Gamma}^{X}[\mathbf D]
    +
    \xi_{\Gamma}
    \mathbf S_{\Gamma}
    \mathbf D
    \mathbf S_{\Gamma},
    \label{eq:pbc_gamma_ewald_exchange}
\end{align}
where $\mathbf D$ is the response density matrix, $\mathbf S_{\Gamma}$ is the
$\Gamma$-point overlap matrix, and $\xi_{\Gamma}>0$ is the Ewald divergence
(Madelung) constant of the supercell. Here $\mathbf K_{\Gamma}^{X}$ denotes the
exact-exchange contraction, to which the exchange fraction is applied as in
Eq.~\eqref{eq:K_general}, so that the Madelung term follows the same divergence
convention as the reference calculation rather than being an independent
correction appended to the response.

The zero-mode contribution to the spin-adaptation correction vanishes rather than
being removed by an additional correction. The $\mathbf G=\mathbf 0$ term of a
$\Gamma$-point two-electron integral,
$(pq|rs)_{\Gamma}|_{\mathbf G=\mathbf 0}
=\frac{1}{\Omega}\delta_{pq}v_C(\mathbf 0)\delta_{rs}$, is nonzero only if both
orbital pairs are diagonal. Here $v_C(\mathbf G)=4\pi/|\mathbf G|^{2}$ for
$\mathbf G\neq\mathbf 0$ is the Fourier-space Coulomb kernel, while its
zero-mode value $v_C(\mathbf 0)$ is specified separately by the convention of
the reference calculation. The spin-conserving realization
$\Delta\mathbf A^{\mathrm{S\text{-}RPA}}_{\Gamma}$ is built from the polarization
matrix
$F^{S}_{pq}=\frac{1}{2}(F^{\mathrm{HF},\beta}_{pq}-F^{\mathrm{HF},\alpha}_{pq})
=\frac{1}{2}\sum_t(pt|tq)$\cite{Li2011XTDDFT}, whose indices $p$ and $q$ are both
doubly occupied or both virtual, whereas $t$ is open-shell; a $\mathbf G=\mathbf 0$
contribution would require $p=q=t$, which is impossible. The same cancellation holds for the entire spin-flip-down realization
$\Delta\mathbf A^{\mathrm{TCIS}}_{\Gamma}=\mathbf A_{\Gamma}(S_i)-\mathbf A_{\Gamma}^{\mathrm{SF\text{-}CIS}}$:
shifting the Coulomb kernel by a spatial constant $C$ adds
$\delta\hat H=\frac{C}{2}\hat N(\hat N-1)$ to the Hamiltonian, which shifts the
reference state and every $N$-electron excited configuration equally and thus
cancels in both $\mathbf A_{\Gamma}(S_i)$ and $\mathbf A_{\Gamma}^{\mathrm{SF\text{-}CIS}}$
after subtracting the reference energy (consistent with the fact that the
additional blocks of $\Delta\mathbf A^{\mathrm{TCIS}}_{\Gamma}$ are built from
integrals such as $(ui|jv)$ and $(au|vb)$ connecting orthogonal
subspaces\cite{Zhao2026XSFTDA}). 
This $\Gamma$-point formulation is used for all periodic results reported below.

\begin{figure*}[!tp]
	\centering
	\includegraphics[width=\textwidth]{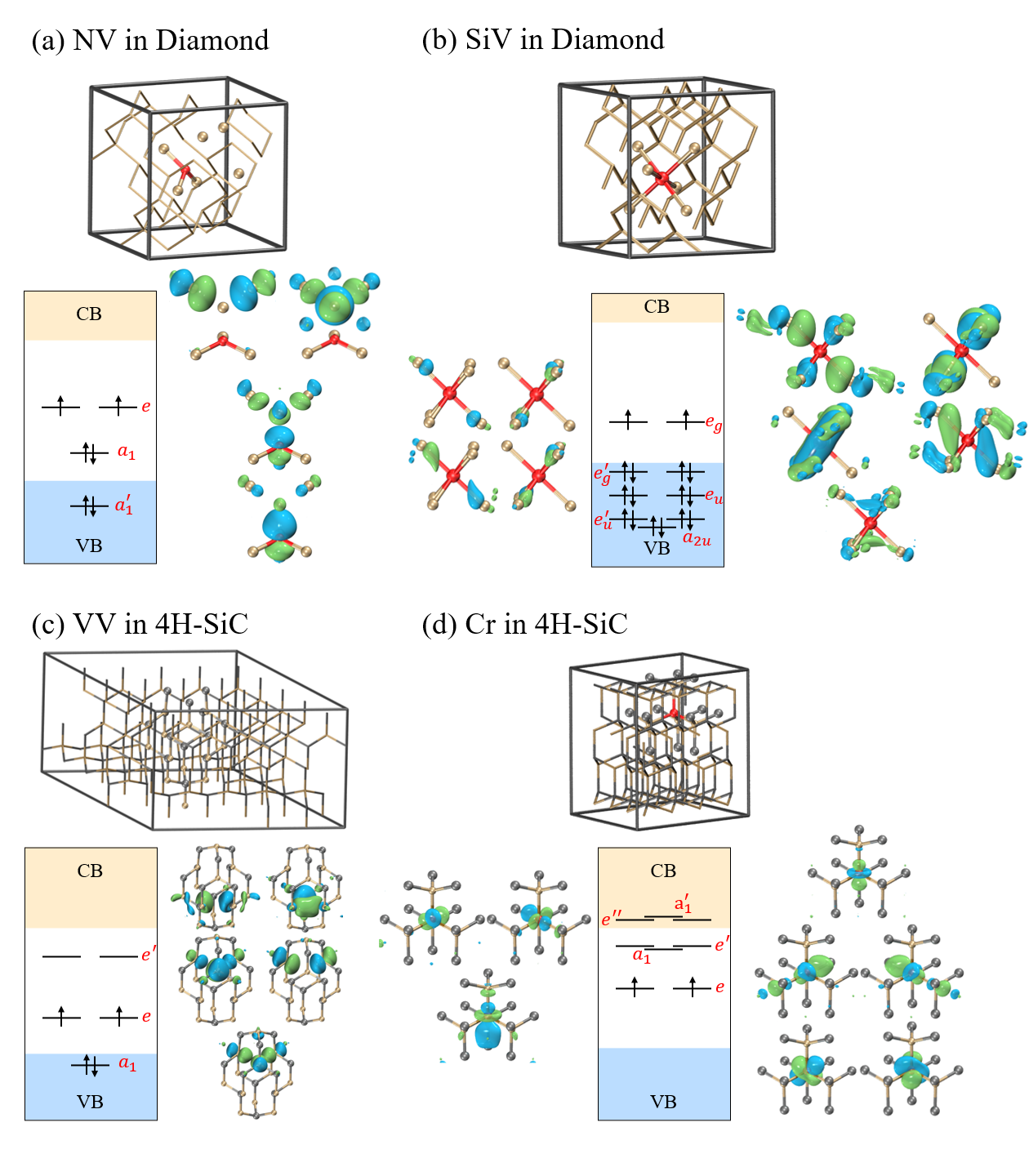}
	\caption{Defect structures, qualitative defect-level diagrams, and ROKS orbitals relevant to the target excitations for (a) the negatively charged nitrogen-vacancy ($\mathrm{NV}^{-}$) center in diamond, (b) the neutral silicon-vacancy ($\mathrm{SiV}^{0}$) center in diamond, (c) the neutral $kk$ divacancy ($kk$--$\mathrm{VV}^{0}$) in 4H-SiC, and (d) the $\mathrm{Cr}^{4+}$ impurity in 4H-SiC. The valence-band (VB) and conduction-band (CB) regions are indicated.}
	\label{fig:defect_orbitals_triplet}
\end{figure*}

\subsection{Implementation Details}

All calculations were performed with the XTDDFT program\cite{XTDDFT}. The UKS and ROKS
references and electronic integrals were provided by GPU4PySCF\cite{Sun2018PySCF,Sun2020PySCF,Li2025GPU4PySCF}. All X(SF)-TDA and X-TDA calculations employed ROKS orbital references; U(SF)-TDA and U-TDA calculations employed UKS orbital references for all systems except the main-text $\mathrm{Cr}^{4+}$ comparison, where ROKS orbitals were used (with B3LYP UKS results provided in the Supporting Information).

B3LYP\cite{Becke1993B3LYP, Lee1988LYP, Stephens1994B3LYP} and PBE0\cite{Perdew1996PBE, Adamo1999PBE0} were used in all calculations. For the spin-flip calculations reported here, the MCOL exchange--correlation
kernel\cite{Pu2023NoncollinearDFT,Li2023Multicollinear}
(Eq.~\eqref{eq:multicollinear_kernel}) was employed; for periodic calculations,
the density-functional part of the spin-flip kernel was evaluated on the
periodic real-space grid with the supercell volume $\Omega$ as the integration
domain. The def2-SVP basis set\cite{Weigend2005def2} was used for Cr- and Fe-containing defects, and
cc-pVDZ\cite{Dunning1989ccpVDZ} was used for all other systems.
For XSF-TDA with the MCOL kernel, the scaling factor $g_X^{\mathrm{MCOL}}(c_X)$
of Eq.~\eqref{eq:gX_MCOL} was used ($0.1584$ for B3LYP and $0.11875$ for
PBE0)\cite{Zhao2026XSFTDA,Zhao2026MCOL}.

\begin{figure*}[!t]
	\centering
	\includegraphics[width=\textwidth]{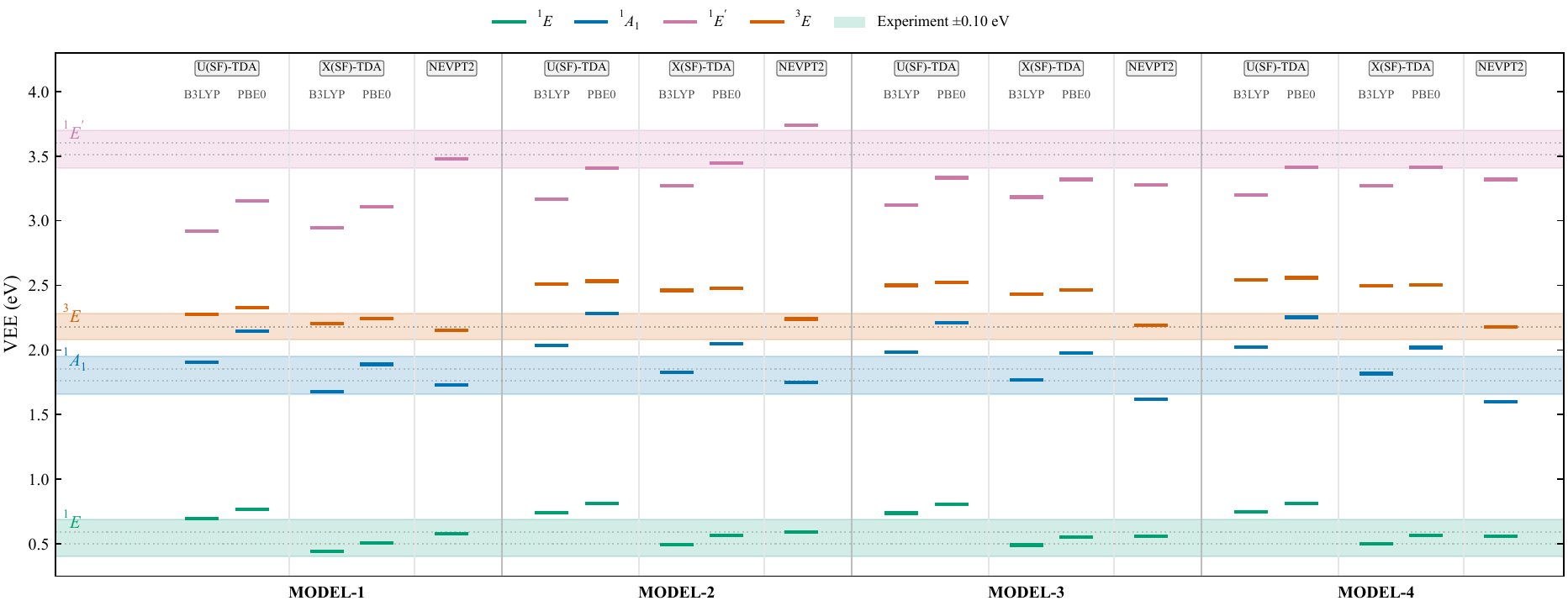}
	\caption{Vertical excitation energies (VEEs) of the four hydrogen-terminated $\mathrm{NV}^{-}$ cluster models proposed in Ref.~\citenum{benedek2025accurate}. Colored horizontal bars denote the ${}^{1}E$ (green), ${}^{1}A_1$ (blue), ${}^{3}E$ (orange), and ${}^{1}E^{\prime}$ (magenta) states obtained with U(SF)-TDA, X(SF)-TDA, and NEVPT2(6e,4o); B3LYP and PBE0 results are shown separately for the TDA calculations. The NEVPT2 calculations employed SA(8S+5T)-CASSCF(6e,4o) orbitals.\cite{benedek2025accurate} The experimental reference values compiled from Refs.~\citenum{davies1976optical,kehayias2013infrared,goldman2015phonon,Goldman2015PRB,Goldman2017Erratum,luu2024nitrogen} are shown as horizontal bands of $\pm0.10$~eV, shaded in the color of the corresponding state (${}^{1}E$, green; ${}^{1}A_1$, blue; ${}^{3}E$, orange; ${}^{1}E^{\prime}$, magenta), and the dashed lines serve as guides to the eye. The ${}^{1}E$ and ${}^{1}A_1$ experimental values are indirect estimates derived from the infrared singlet transition and the ${}^{3}E-{}^{1}A_1$ separation, whereas the ${}^{1}E^{\prime}$ window is assigned from transient-absorption zero-phonon lines. Energies are given in eV.}
	\label{fig:nv_cluster_benchmark}
\end{figure*}

For periodic hybrid-functional calculations, Coulomb and exact-exchange
response terms were evaluated using periodic Gaussian
density-fitting integrals from GPU4PySCF, whose CDERI tensors are constructed
with the range-separated density-fitting algorithm\cite{Sun2017MDF,Ye2021RSGDF, Ye2021SRScreening}. The Ewald
exchange-divergence correction used in the ground-state reference was included
consistently in the exact-exchange response.

\section{Results}

To test the performance of X(SF)-TDA for vertical excitation energies of point defects, we first summarize the point-defect models considered in this
work. The systems with triplet ground states comprise the negatively charged
nitrogen-vacancy ($\mathrm{NV}^{-}$) center in diamond ($C_{3v}$ symmetry;
Figure~\ref{fig:defect_orbitals_triplet}a), the neutral silicon-vacancy
($\mathrm{SiV}^{0}$) center in diamond ($D_{3d}$;
Figure~\ref{fig:defect_orbitals_triplet}b), the neutral $kk$ divacancy
($kk$--$\mathrm{VV}^{0}$) in 4H-SiC ($C_{3v}$;
Figure~\ref{fig:defect_orbitals_triplet}c), and the substitutional
$\mathrm{Cr}^{4+}$ impurity at the Si site
($\mathrm{Cr}_{\mathrm{Si}}$) in
4H-SiC ($C_{3v}$; Figure~\ref{fig:defect_orbitals_triplet}d). The converged ROKS orbitals relevant to the
defect excitations are
shown alongside the corresponding structures and qualitative level diagrams
in Figure~\ref{fig:defect_orbitals_triplet}.

To examine a higher-spin reference, we also considered the
$\mathrm{Fe}_{\mathrm{Al}}$ defect in AlN, which has $C_{3v}$ symmetry and a
high-spin $S=5/2$, ${}^{6}A_1$ ground state.\cite{otis2025strongly} Its
converged ROKS defect orbitals are shown in
Figure~\ref{fig:defect_orbitals_fe}. 

All defect geometries were
adopted from previous studies: the hydrogen-terminated $\mathrm{NV}^{-}$ cluster
models from Ref.~\citenum{benedek2025accurate}, the periodic
$\mathrm{NV}^{-}$ and $kk$--$\mathrm{VV}^{0}$ cells from
Ref.~\citenum{li2024accurate}, the $\mathrm{SiV}^{0}$ and $\mathrm{Cr}^{4+}$
cells from Ref.~\citenum{ma2020quantum}, and the $\mathrm{Fe}_{\mathrm{Al}}$
cell from Ref.~\citenum{otis2025strongly}.

\subsection{Negatively Charged NV Center in Diamond}

\begin{figure*}[!t]
	\centering
	\includegraphics[width=\textwidth]{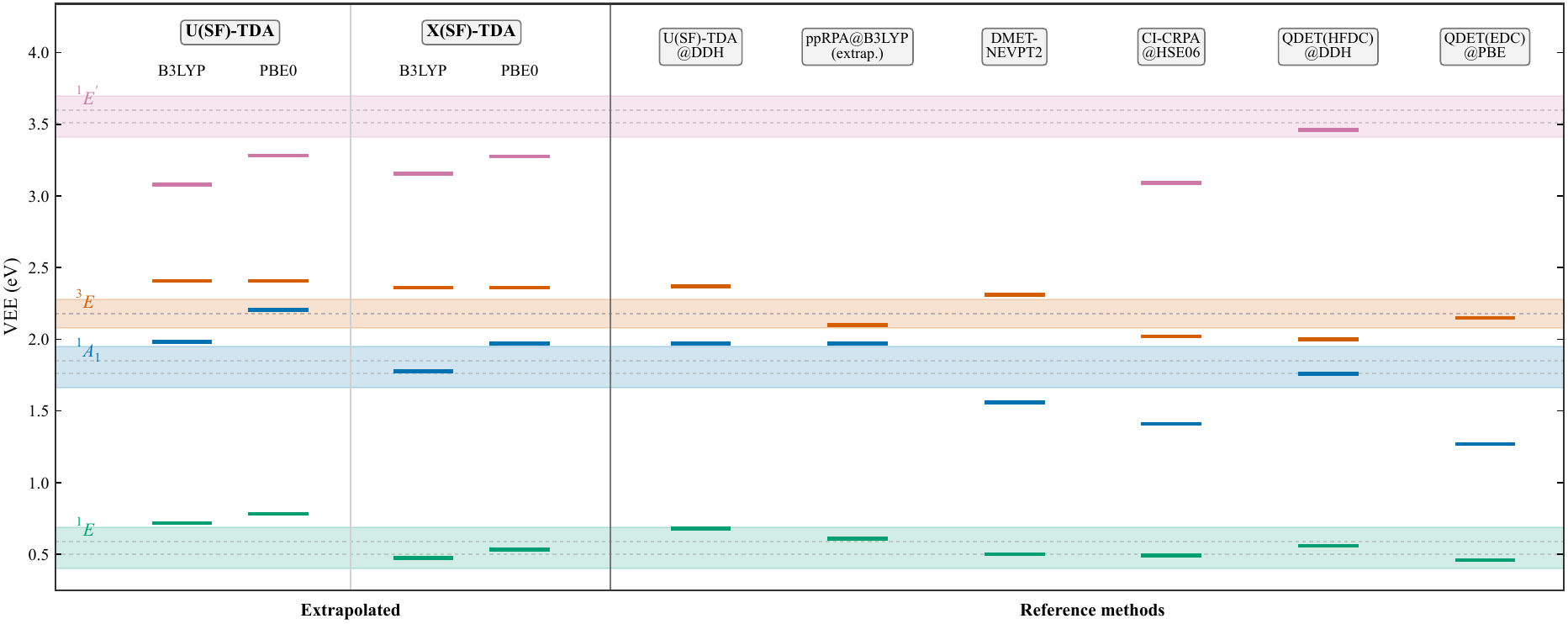}
	\caption{Dilute-limit vertical excitation energies from the ${}^{3}A_2$ ground state of periodic $\mathrm{NV}^{-}$ in diamond obtained with U(SF)-TDA/U-TDA and X(SF)-TDA/X-TDA using the B3LYP and PBE0 functionals, compared with literature reference methods. Dilute-limit values were obtained by the two-point extrapolation described in the text. Green, blue, magenta, and orange bars denote the ${}^{1}E$, ${}^{1}A_1$, ${}^{1}E^{\prime}$, and ${}^{3}E$ states, respectively; the experimental reference values are shown as bands shaded in the color of the corresponding state. Numerical results, spin-contamination diagnostics, and reference data are given in Table~\ref*{tab:nv_periodic_excitation_energies} of the Supporting Information. Energies are given in eV.}
	\label{fig:nv_periodic_excitation_levels}
\end{figure*}

\begin{figure*}[!t]
	\centering
	\includegraphics[width=0.77\textwidth]{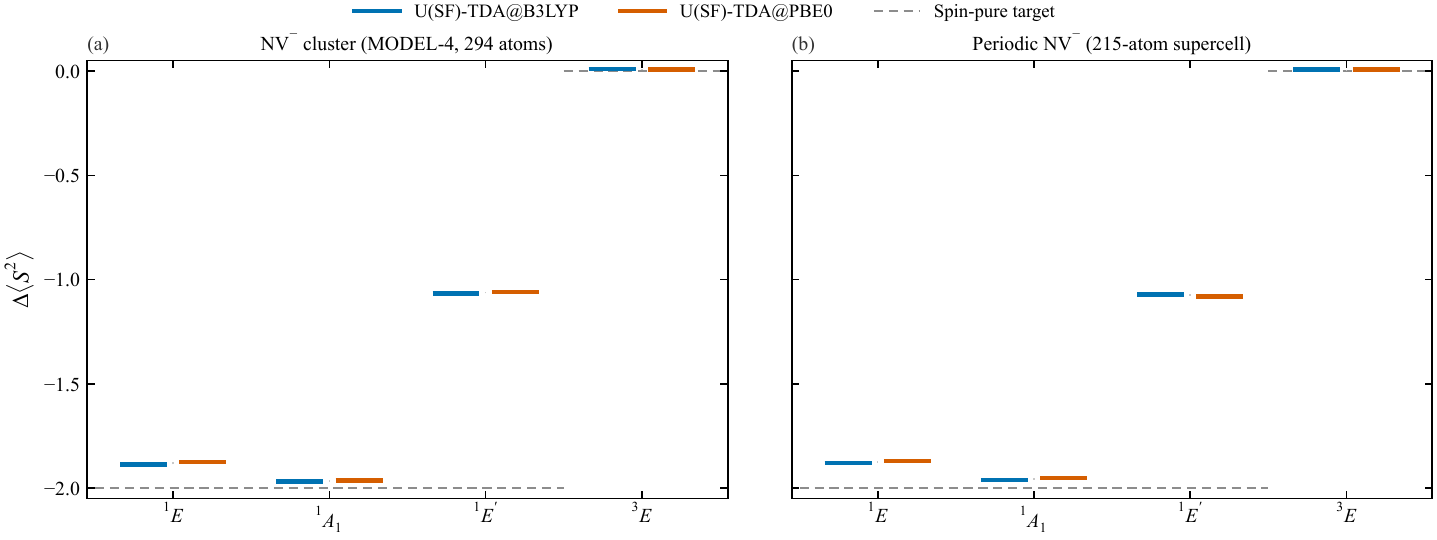}
	\caption{Signed spin diagnostics from U(SF)-TDA, $\Delta\langle\hat S^{2}\rangle=\langle\hat S^{2}\rangle_{\mathrm{state}}-\langle\hat S^{2}\rangle_{\mathrm{reference}}$, for (a) the $\mathrm{NV}^{-}$ cluster MODEL-4 (294 atoms) and (b) the 215-atom periodic $\mathrm{NV}^{-}$ supercell. The states follow the order of Tables~\ref*{tab:nv_cluster_benchmark} and~\ref*{tab:nv_periodic_excitation_energies}. Within each state the left and right bars are B3LYP (blue) and PBE0 (orange), and the dashed lines mark the spin-pure limits of the triplet reference ($-2$ for singlet roots, $0$ for triplet roots). The values were taken from the full-precision $\langle\hat S^{2}\rangle$ before rounding. X(SF)-TDA is not shown because its spin-adapted states have definite total spin by construction.}
	\label{fig:spin_contamination_nv}
\end{figure*}

Because X(SF)-TDA had previously been assessed only for molecular systems, we first established a cluster-to-periodic benchmark using the four $\mathrm{NV}^{-}$ cluster models introduced by Benedek et al.\cite{benedek2025accurate}. The complete numerical results are reported in Table~\ref*{tab:nv_cluster_benchmark} of the Supporting Information, and the trends are summarized in Figure~\ref{fig:nv_cluster_benchmark}. Across the four cluster sizes and both functionals, X(SF)-TDA consistently lowers the ${}^{1}E$ and ${}^{1}A_1$ excitation energies relative to U(SF)-TDA, generally improving agreement with the experimental estimates and the NEVPT2(6e,4o) results\cite{benedek2025accurate} obtained with SA(8S+5T)-CASSCF orbitals. In contrast, spin adaptation changes the ${}^{1}E^{\prime}$ energies by no more than 0.10 eV: B3LYP increases them by 0.03--0.10 eV, whereas the PBE0 changes range from $-0.04$ to 0.04 eV. The spin-contamination diagnostics also depend strongly on the target state. For the two lowest singlet roots, $|\Delta\langle\hat S^2\rangle|=1.85$--1.97, close to the spin-pure value of 2, whereas the ${}^{1}E^{\prime}$ roots have values of 1.04--1.07; the U-TDA triplet roots remain close to their spin-pure value of 0, with $\Delta\langle\hat S^2\rangle\approx+0.01$. PBE0 generally yields higher VEEs than B3LYP. For MODEL-4, the B3LYP X(SF)-TDA values of 0.50 and 1.82 eV for ${}^{1}E$ and ${}^{1}A_1$, respectively, fall within the experimental windows of 0.50--0.59 and 1.76--1.85 eV. The B3LYP and PBE0 X(SF)-TDA ${}^{1}E^{\prime}$ energies are 3.27 and 3.41 eV, respectively, compared with 3.32 eV from NEVPT2(6e,4o)\cite{benedek2025accurate} and the experimentally assigned range of 3.51--3.60 eV. Thus, B3LYP closely reproduces the NEVPT2 result, while PBE0 lies closer to the experimental range but still underestimates its lower bound by 0.10 eV. The X-TDA ${}^{3}E$ energy is 2.50 eV with both functionals, 0.32 eV above both the NEVPT2(6e,4o) value and the experimental estimate of 2.18 eV. The cluster benchmark therefore supports extending the spin-adapted treatment to periodic point defects, while identifying the remaining errors in the higher singlet and triplet excitations. The corresponding signed spin diagnostics for MODEL-4 are shown in Figure~\ref{fig:spin_contamination_nv}(a).

We next applied X(SF)-TDA to periodic $\mathrm{NV}^{-}$ supercells containing 63 and 215 atoms. The complete 215-atom and dilute-limit numerical results are reported in Table~\ref*{tab:nv_periodic_excitation_energies} of the Supporting Information. We first examine the 215-atom data. At the B3LYP level, X(SF)-TDA changes the $^{1}E$, $^{1}A_1$, and $^{1}E^{\prime}$ energies from 0.72, 1.94, and 2.98 eV to 0.47, 1.72, and 3.04 eV, respectively, while X-TDA changes the $^{3}E$ energy from 2.37 to 2.33 eV. The corresponding PBE0 energies change from 0.78, 2.15, 3.17, and 2.38 eV to 0.53, 1.91, 3.15, and 2.33 eV. The spin-contamination diagnostics reported in Table~\ref*{tab:nv_periodic_excitation_energies} were evaluated for this 215-atom supercell. For a spin-pure triplet-to-singlet transition, $|\Delta\langle\hat S^2\rangle|$ should equal 2. The U(SF)-TDA values of 1.87--1.96 for the two lowest singlet roots therefore correspond to residual deviations of 0.04--0.13 from the spin-pure limit, whereas the $^{1}E^{\prime}$ roots show larger residual deviations of 0.92--0.93. In contrast, the U-TDA triplet roots differ from their spin-pure limit of 0 by only approximately 0.01. The greater residual spin contamination of the two lowest U(SF)-TDA singlet roots provides a qualitative rationale for the more pronounced effect of spin adaptation on their VEEs than on the triplet VEE. The dominant configuration components of these 215-atom excited states are reported in Table~\ref*{tab:nv_215_dominant_configurations} of the Supporting Information. The signed spin diagnostics for this supercell are shown in Figure~\ref{fig:spin_contamination_nv}(b).

To estimate the dilute-limit VEEs, we combined the 63-atom results reported in Table~\ref*{tab:nv_63_excitation_energies} of the Supporting Information with the 215-atom results and performed a two-point linear extrapolation (Eq.~\eqref{eq:finite_size}), following the procedure used for the ppRPA reference values of Ref.~\citenum{li2024accurate},
\begin{equation}
E\left(\frac{1}{N_{\mathrm{atom}}}\right)=E_{\infty}+\frac{a}{N_{\mathrm{atom}}},
\label{eq:finite_size}
\end{equation}
where $E_{\infty}$ is the infinite-supercell limit. Figure~\ref{fig:nv_periodic_excitation_levels} summarizes the resulting dilute-limit spectrum and its comparison with reference methods. At the B3LYP level, the extrapolated $^{1}E$ and $^{1}A_1$ energies change from 0.72 and 1.98 eV with U(SF)-TDA to 0.47 and 1.78 eV with X(SF)-TDA; the corresponding PBE0 values change from 0.78 and 2.20 eV to 0.53 and 1.97 eV. The ${}^{1}E$ values lie within 0.14 eV of the ppRPA@B3LYP (0.61 eV)\cite{li2024accurate}, DMET-NEVPT2 (0.50 eV)\cite{haldar2023local}, and QDET@DDH(HFDC) (0.56 eV)\cite{ma2021quantum} results, and the PBE0 value of 0.53 eV falls inside the experimental window of 0.50--0.59 eV, whereas the B3LYP value of 0.47 eV lies 0.03 eV below its lower bound. For ${}^{1}A_1$, the B3LYP value of 1.78 eV is 0.02 eV above the QDET value and lies inside the experimental window of 1.76--1.85 eV, whereas the PBE0 value of 1.97 eV coincides with that of ppRPA@B3LYP but exceeds the window by 0.12 eV. For the higher-lying $^{1}E^{\prime}$ state, the extrapolated B3LYP energy increases from 3.08 to 3.15 eV, whereas the PBE0 value remains 3.28 eV. The X(SF)-TDA values lie between the CI-CRPA (3.09 eV) and QDET@DDH(HFDC) (3.46 eV) results but remain below the experimentally assigned range of 3.51--3.60 eV. For the $^{3}E$ state, U-TDA gives an extrapolated energy of 2.41 eV with both functionals, whereas X-TDA gives 2.36 eV with both functionals. These U-TDA and X-TDA values overestimate the experimental value of 2.18 eV by 0.18--0.23 eV and are all close to the U-TDA@DDH result of 2.37 eV.

\subsection{Other Point Defects with Triplet Ground States}

\begin{figure*}[!t]
	\centering
	\includegraphics[width=\textwidth]{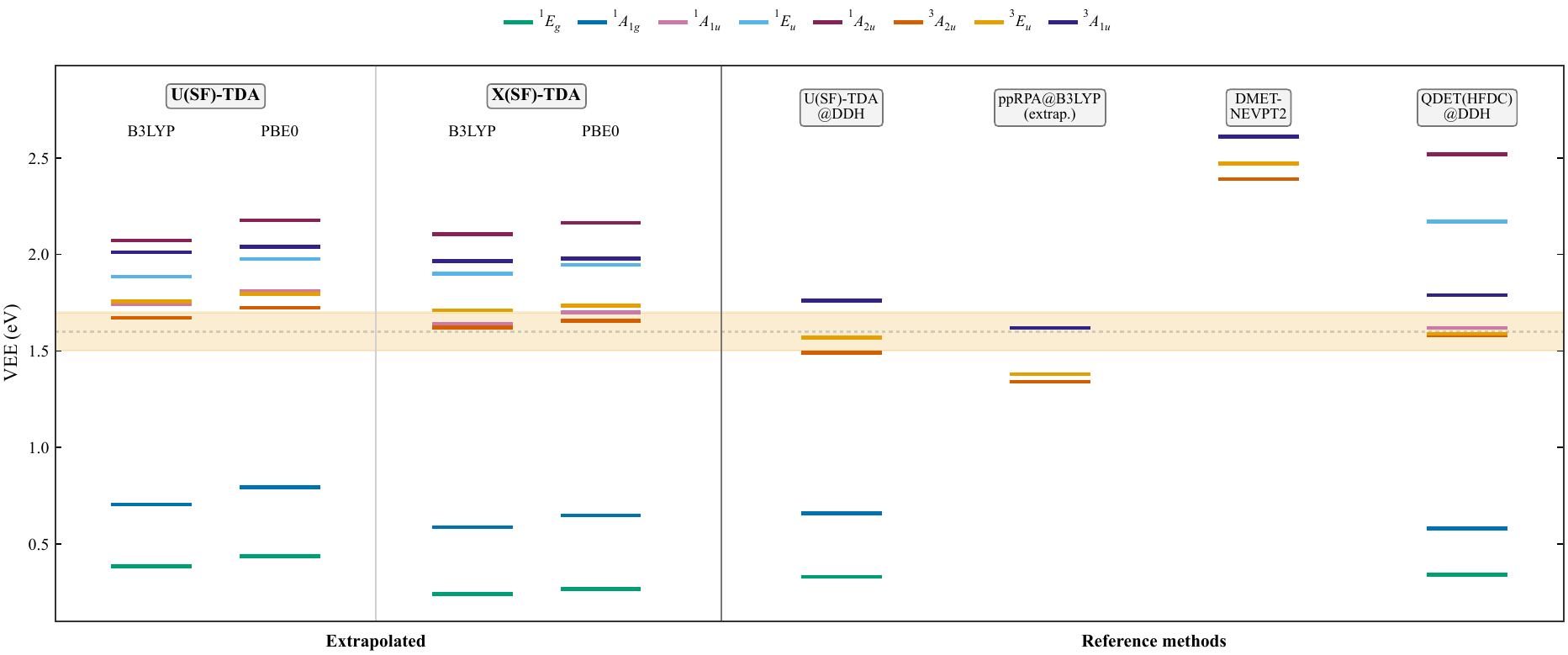}
	\caption{Dilute-limit vertical excitation energies from the ${}^{3}A_{2g}$ ground state of periodic SiV$^{0}$ in diamond obtained with U(SF)-TDA/U-TDA and X(SF)-TDA/X-TDA using the B3LYP and PBE0 functionals, compared with literature reference methods. Dilute-limit values were obtained by the two-point extrapolation described in the text. The experimental reference is the optically active ${}^{3}A_{2g}\rightarrow{}^{3}E_u$ excitation: the transition is marked by a band shaded in the color of the ${}^{3}E_u$ state (orange) and the dotted line indicates its estimated vertical excitation energy of 1.60~eV. Numerical results, spin-contamination diagnostics, and reference data are given in Table~\ref*{tab:siv_periodic_excitation_energies} of the Supporting Information. Energies are given in eV.}
	\label{fig:siv_periodic_excitation_levels}
\end{figure*}

\begin{figure*}[!t]
	\centering
	\includegraphics[width=0.77\textwidth]{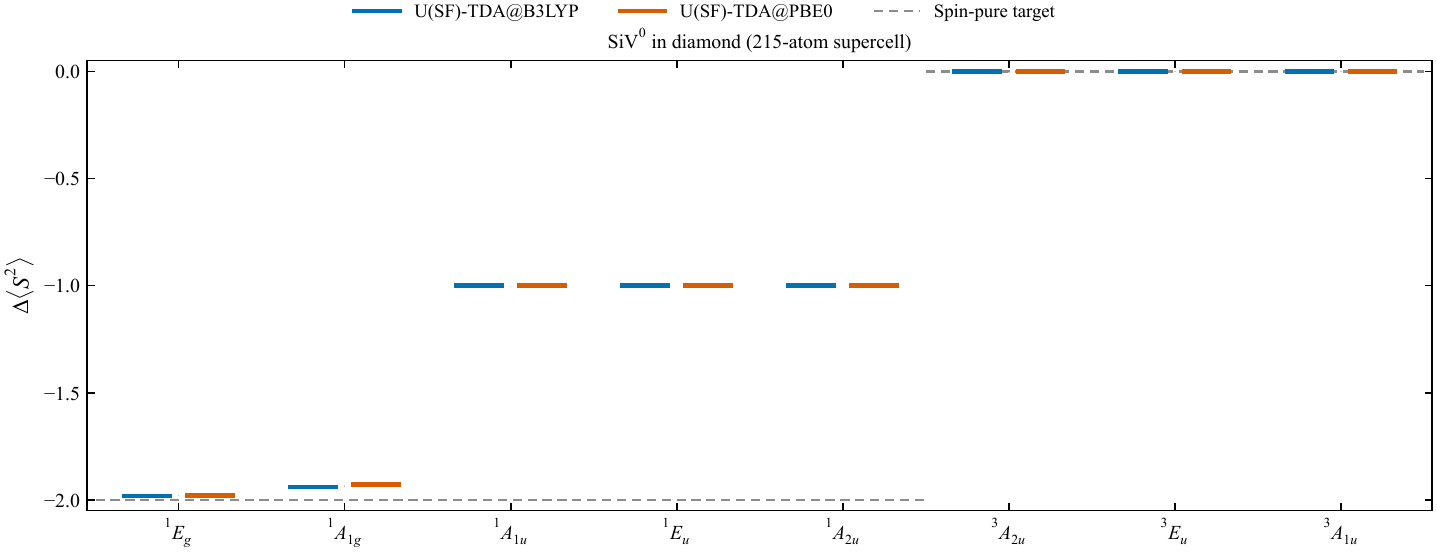}
	\caption{Signed U(SF)-TDA spin diagnostics for the 215-atom $\mathrm{SiV}^{0}$ supercell, in the state order of Table~\ref*{tab:siv_215_dominant_configurations}. Within each state the left and right bars are B3LYP (blue) and PBE0 (orange), and the dashed lines mark the spin-pure limits of the triplet reference ($-2$ for singlet roots, $0$ for triplet roots); the values come from the full-precision $\langle\hat S^{2}\rangle$ before rounding. X(SF)-TDA is omitted because its spin-adapted states have definite total spin by construction.}
	\label{fig:spin_contamination_siv}
\end{figure*}

We first consider neutral SiV$^{0}$ in diamond. The complete 215-atom and dilute-limit numerical results are reported in Table~\ref*{tab:siv_periodic_excitation_energies} of the Supporting Information. For the 215-atom supercell, X(SF)-TDA lowers the two lowest singlet excitation energies, ${}^{1}E_g$ and ${}^{1}A_{1g}$, from 0.36 and 0.67 eV to 0.23 and 0.56 eV with B3LYP and from 0.41 and 0.75 eV to 0.25 and 0.61 eV with PBE0. The changes for the higher singlet states are less uniform: the B3LYP energies of the ${}^{1}A_{1u}$, ${}^{1}E_u$, and ${}^{1}A_{2u}$ states change from 1.94, 2.11, and 2.32 eV to 1.84, 2.12, and 2.39 eV, respectively, whereas the corresponding PBE0 values change from 2.01, 2.20, and 2.43 eV to 1.91, 2.17, and 2.44 eV. X-TDA lowers the three triplet excitation energies by only 0.04--0.06 eV. The spin-contamination diagnostics reported in Table~\ref*{tab:siv_periodic_excitation_energies} for the 215-atom supercell show that the two lowest U(SF)-TDA singlet roots are close to the spin-pure limit, with $|\Delta\langle\hat S^2\rangle|=1.93$--1.98, while the higher singlet roots have values of approximately 1.00; the U-TDA triplet roots remain essentially spin pure. Using the same two-point extrapolation as for NV$^{-}$, Figure~\ref{fig:siv_periodic_excitation_levels} summarizes the dilute-limit spectrum and its comparison with reference methods. The X(SF)-TDA ${}^{1}E_g$, ${}^{1}A_{1g}$, and ${}^{1}A_{1u}$ energies are 0.24, 0.59, and 1.64 eV with B3LYP and 0.27, 0.65, and 1.70 eV with PBE0. These values agree reasonably with the QDET@DDH(HFDC) results of 0.34, 0.58, and 1.62 eV and, for the two lowest singlets, with the U(SF)-TDA@DDH values of 0.33 and 0.66 eV. For the optically active ${}^{3}E_u$ state, X-TDA gives extrapolated energies of 1.71 and 1.73 eV with B3LYP and PBE0, respectively, compared with 1.76 and 1.80 eV from U-TDA. The X-TDA values of 1.71 and 1.73 eV lie 0.11--0.13 eV above the experimental estimate of 1.60 eV, whereas the U(SF)-TDA@DDH (1.57 eV) and QDET@DDH(HFDC) (1.59 eV) results lie 0.01--0.03 eV below it; the X-TDA energies are thus 0.12--0.16 eV above the two reference calculations. Overall, PBE0 yields slightly higher dilute-limit VEEs than B3LYP for this defect. The corresponding dominant excitation configurations are reported in Table~\ref*{tab:siv_215_dominant_configurations} of the Supporting Information. The corresponding signed spin diagnostics are shown in Figure~\ref{fig:spin_contamination_siv}.

\begin{figure*}[!t]
	\centering
	\includegraphics[width=\textwidth]{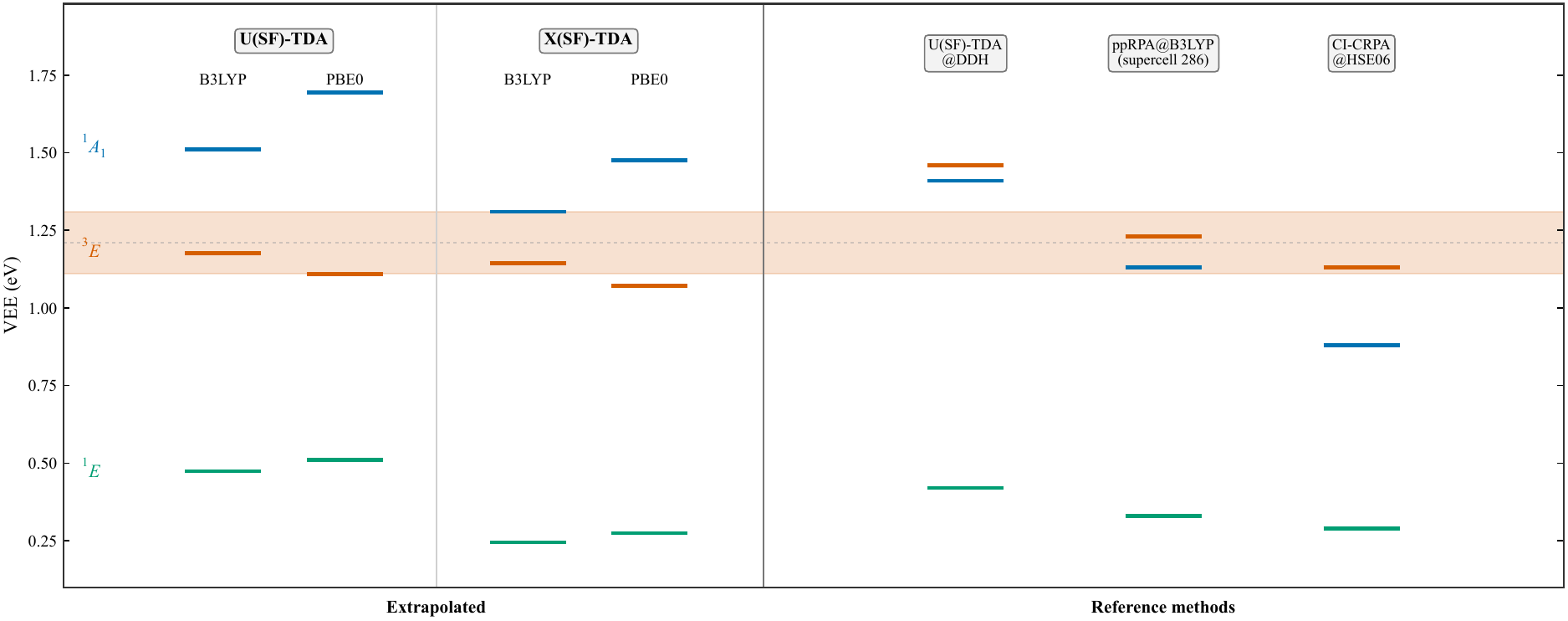}
	\caption{Dilute-limit vertical excitation energies of periodic $kk$--$\mathrm{VV}^{0}$ in 4H-SiC from U(SF)-TDA/U-TDA and X(SF)-TDA/X-TDA at the B3LYP and PBE0 levels, compared with U(SF)-TDA@DDH,\cite{jin2023excited} ppRPA@B3LYP,\cite{li2024accurate} and CI-CRPA\cite{bockstedte2018ab} reference data. Dilute-limit values were obtained by the two-point extrapolation described in the text. Green, blue, and orange bars denote the ${}^{1}E$, ${}^{1}A_1$, and ${}^{3}E$ states. The experimental ${}^{3}A_2\rightarrow{}^{3}E$ estimate (zero-phonon line\cite{jin2021photoluminescence} plus calculated Franck--Condon shift\cite{jin2023excited}) is shown as a band shaded in the color of the ${}^{3}E$ state (orange). Numerical results and spin diagnostics are in Table~\ref*{tab:kk_vv0_periodic_excitation_energies} of the Supporting Information. Energies are given in eV.}
	\label{fig:kk_vv0_periodic_excitation_levels}
\end{figure*}

We next consider the neutral $kk$ divacancy, $kk$--$\mathrm{VV}^{0}$, in 4H-SiC. The complete numerical results are reported in Table~\ref*{tab:kk_vv0_periodic_excitation_energies} of the Supporting Information. For the 286-atom supercell at the B3LYP level, X(SF)-TDA lowers the ${}^{1}E$ and ${}^{1}A_1$ excitation energies from 0.50 and 1.52 eV to 0.26 and 1.31 eV, respectively, whereas X-TDA changes the ${}^{3}E$ energy only from 1.42 to 1.38 eV. In the spin-adapted spectrum, ${}^{3}E$ therefore lies 0.07 eV above ${}^{1}A_1$, consistent with the ordering predicted by the reference methods shown in Figure~\ref{fig:kk_vv0_periodic_excitation_levels}. The corresponding spin-contamination diagnostics are $|\Delta\langle\hat S^2\rangle|=1.81$ and 1.84 for the two U(SF)-TDA singlet roots, compared with the spin-pure value of 2, while the U-TDA triplet root has $\Delta\langle\hat S^2\rangle=0.05$. Thus, as for NV$^{-}$, spin adaptation has a substantially larger effect on the singlet excitation energies than on the triplet excitation energy.

Combining the 126-atom results in Table~\ref*{tab:kk_vv0_126_excitation_energies} of the Supporting Information with the 286-atom data gives the dilute-limit spectra shown in Figure~\ref{fig:kk_vv0_periodic_excitation_levels}. X(SF)-TDA lowers the extrapolated ${}^{1}E$ and ${}^{1}A_1$ energies from 0.47 and 1.51 eV to 0.24 and 1.31 eV, respectively. The ${}^{1}E$ value is close to the CI-CRPA and ppRPA@B3LYP results of 0.29 and 0.33 eV, while the ${}^{1}A_1$ value lies 0.20 eV below the unadapted result (1.31 versus 1.51 eV) and 0.18 eV above the ppRPA@B3LYP value of 1.13 eV. For the ${}^{3}E$ state, U-TDA and X-TDA give 1.18 and 1.14 eV, respectively; both agree well with the experimental estimate of 1.21 eV and the CI-CRPA value of 1.13 eV. Because extrapolation lowers ${}^{3}E$ by 0.24 eV while leaving ${}^{1}A_1$ virtually unchanged ($<0.01$ eV), it reverses their 286-atom ordering, highlighting the sensitivity of this level ordering to finite-size effects. PBE0 shows the same trends, with dilute-limit X(SF)-TDA/X-TDA energies of 0.27, 1.48, and 1.07 eV for ${}^{1}E$, ${}^{1}A_1$, and ${}^{3}E$, respectively (versus 0.51, 1.69, and 1.11 eV with U(SF)-TDA/U-TDA). The dominant B3LYP excitation configurations for the 286-atom supercell are reported in Table~\ref*{tab:kk_vv0_4h_sic_dominant_configurations} of the Supporting Information.

\begin{figure*}[!t]
	\centering
	\includegraphics[width=\textwidth]{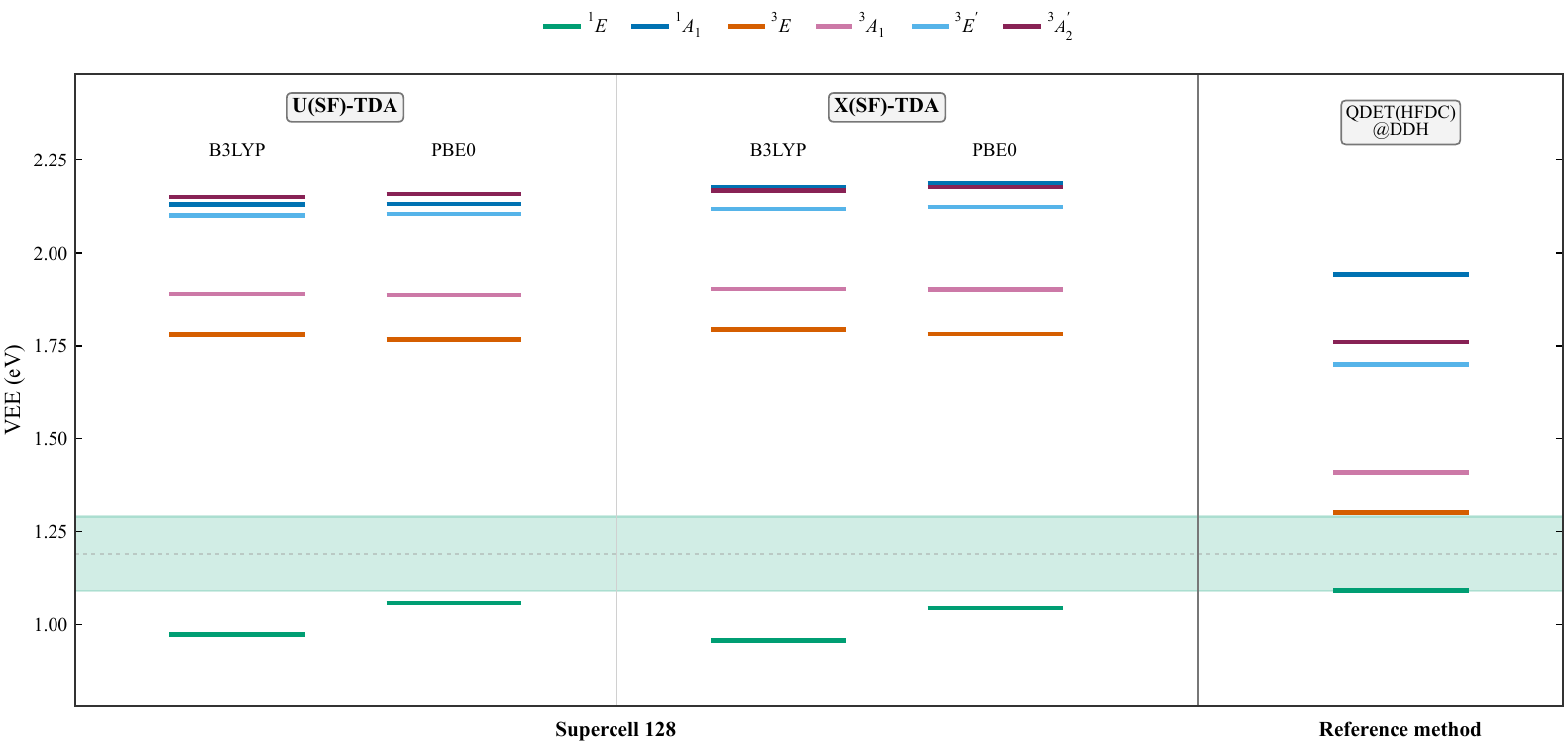}
	\caption{Vertical excitation energies of the $\mathrm{Cr}^{4+}$ impurity in a 128-atom 4H-SiC supercell from U(SF)-TDA/U-TDA and X(SF)-TDA/X-TDA at the B3LYP and PBE0 levels, compared with QDET@DDH(HFDC) reference data.\cite{ma2020quantum} The U(SF)-TDA and U-TDA values shown used ROKS orbitals; the corresponding B3LYP UKS results are given in Table~\ref*{tab:cr_4h_sic_dominant_configurations_UKS}. The experimental ${}^{3}A_2\rightarrow{}^{1}E$ transition is highlighted by a band shaded in the color of the ${}^{1}E$ state (green), and the dotted line marks its ZPL energy of 1.19~eV.\cite{son1999photoluminescence} Numerical results and spin-contamination diagnostics are given in Table~\ref*{tab:excitation_energies_Cr}, and the dominant B3LYP ROKS configurations in Table~\ref*{tab:dominant_configurations_Cr_ROKS}. Energies are given in eV; the experimental reference is a ZPL rather than a vertical excitation energy.}
	\label{fig:cr_periodic_excitation_levels}
\end{figure*}

Finally, we consider the $\mathrm{Cr}^{4+}$ impurity in 4H-SiC. Because the UKS $\alpha$ and $\beta$ orbitals differ appreciably in ordering and spatial character, Figure~\ref{fig:cr_periodic_excitation_levels} compares U(SF)-TDA/U-TDA and X(SF)-TDA/X-TDA on a common ROKS orbital reference (B3LYP UKS results are given in Table~\ref*{tab:cr_4h_sic_dominant_configurations_UKS} of the Supporting Information). All results for this defect were obtained in the single 128-atom supercell, and no finite-size extrapolation was applied. At the B3LYP level, spin adaptation changes the ${}^{1}E$ and ${}^{1}A_1$ energies from 0.97 and 2.13 eV to 0.96 and 2.17 eV, respectively. The corresponding PBE0 values change from 1.06 and 2.13 eV to 1.04 and 2.18 eV. For the four triplet excitations, X-TDA changes the U-TDA energies by only 0.01--0.02 eV with either functional. The ROKS spin diagnostics in Table~\ref*{tab:excitation_energies_Cr} show that the U(SF)-TDA ${}^{1}E$ root is close to the spin-pure singlet limit, with $\Delta\langle\hat S^2\rangle=-1.99$, whereas the ${}^{1}A_1$ root has values of $-1.01$ and $-0.95$ with B3LYP and PBE0, respectively. The triplet roots remain close to their spin-pure limit, with $\Delta\langle\hat S^2\rangle=0.05$--0.08. Thus, although the ${}^{1}A_1$ root shifts by only 0.04--0.05 eV upon spin adaptation despite appreciable residual spin contamination, the B3LYP configuration analysis in Table~\ref*{tab:dominant_configurations_Cr_ROKS} shows that its dominant character changes substantially from open--virtual to open--open excitations, indicating significant state reorganization rather than a simple perturbative energy shift of the same configuration.
For ${}^{1}E$, X(SF)-TDA gives 0.96 eV with B3LYP and 1.04 eV with PBE0; PBE0 lies closer to QDET@DDH(HFDC) (1.09 eV) and the experimental ZPL (1.19 eV), although comparison with the ZPL is only qualitative since the relaxation and zero-point energy corrections ($E_{\mathrm{VEE}}-E_{\mathrm{ZPL}}=\lambda_{\mathrm{ES}}-\Delta\mathrm{ZPE}$) are not included. For ${}^{1}A_1$, X(SF)-TDA gives 2.17--2.18 eV, approximately 0.23--0.24 eV above the QDET value of 1.94 eV. The four X-TDA triplet energies span 1.79--2.17 eV with B3LYP and 1.78--2.18 eV with PBE0; these values exceed the corresponding QDET results by approximately 0.41--0.49 eV. Except for the ${}^{1}E$ state, for which PBE0 raises the energy by 0.08--0.09 eV relative to B3LYP, the functional dependence is no greater than 0.01 eV.

\FloatBarrier
\subsection{Iron Impurity in Aluminum Nitride with a Sextet Ground State}
\begin{figure}[t]
	\centering
	\includegraphics[width=0.48\textwidth]{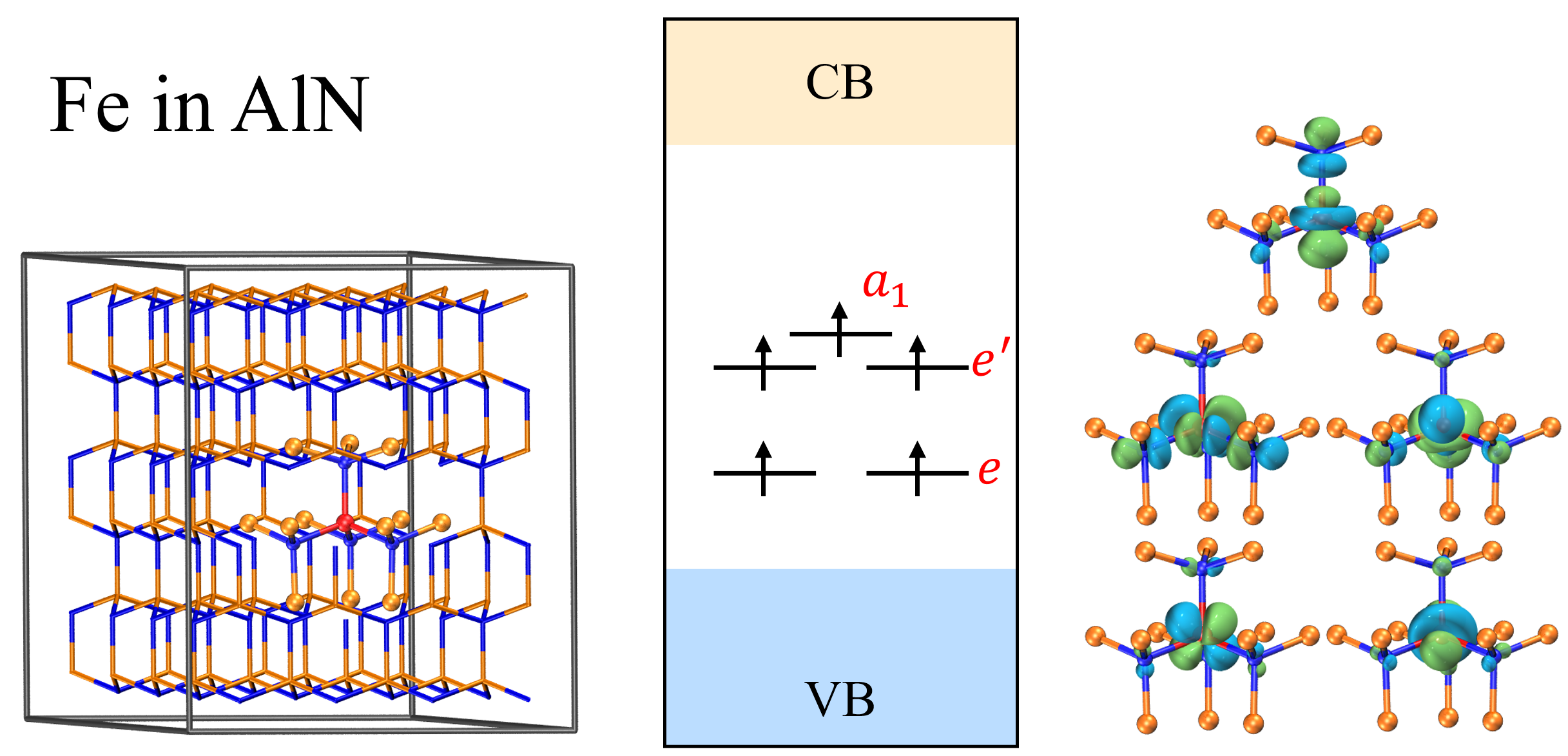}
	\caption{Defect structure, qualitative defect-level diagram, and ROKS orbitals relevant to the target excitations of the $\mathrm{Fe}_{\mathrm{Al}}$ defect in AlN. The calculation used the def2-SVP basis set; the valence-band (VB) and conduction-band (CB) regions are indicated.}
	\label{fig:defect_orbitals_fe}
\end{figure}
\begin{figure*}[!t]
	\centering
	\includegraphics[width=\textwidth]{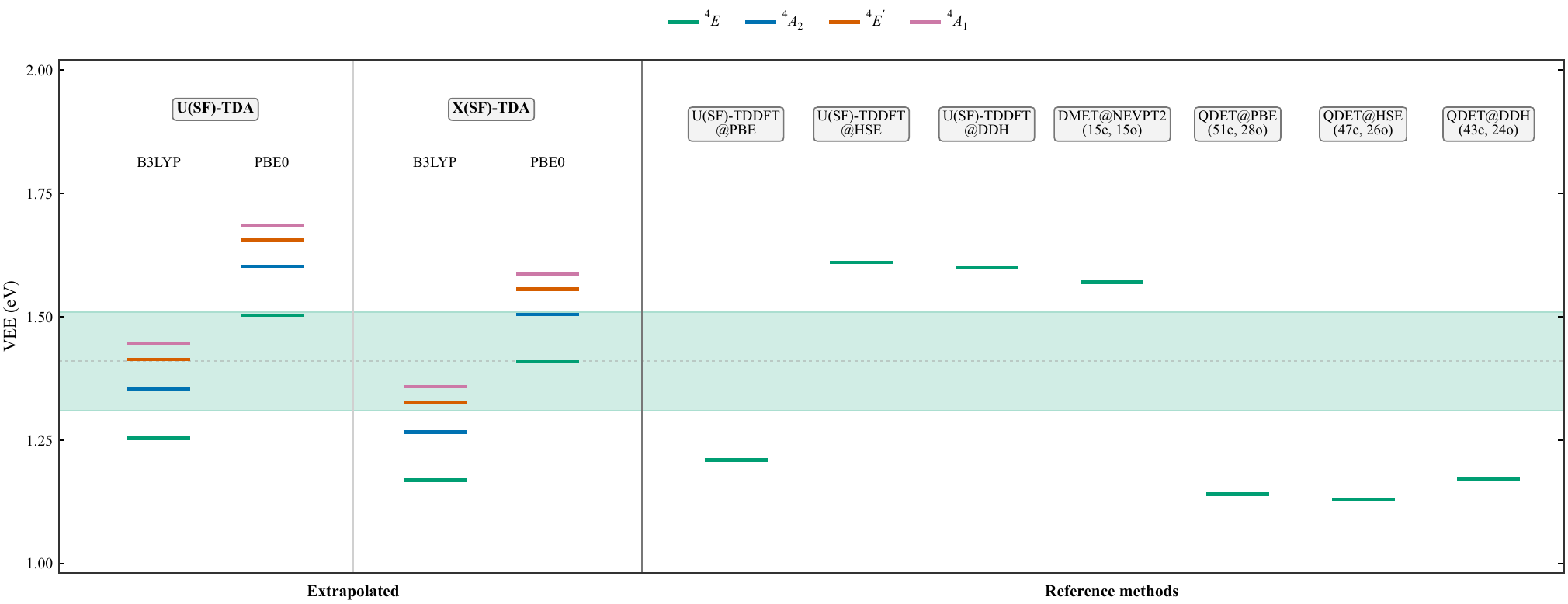}
	\caption{Dilute-limit vertical excitation energies of the $\mathrm{Fe}_{\mathrm{Al}}$ defect in AlN from U(SF)-TDA and X(SF)-TDA at the B3LYP and PBE0 levels, compared with U(SF)-TDDFT, DMET@NEVPT2, and QDET reference data.\cite{otis2025strongly} Green, blue, orange, and magenta bars denote the ${}^{4}E$, ${}^{4}A_2$, ${}^{4}E^{\prime}$, and ${}^{4}A_1$ states. The literature values were obtained from the reported adiabatic excitation energies plus an excited-state Franck--Condon shift of 0.11 eV.\cite{otis2025strongly} A band shaded in the color of the ${}^{4}E$ state (green) and a dotted line mark the estimated experimental vertical energy of 1.41~eV (the same shift added to the zero-phonon line).\cite{baur1994determination} Excitation energies and reference data are given in Table~\ref*{tab:fe_aln_excitation_energies}, and the dominant configurations in Table~\ref*{tab:fe_aln_dominant_configurations}. Energies are given in eV.}
	\label{fig:fe_periodic_excitation_levels}
\end{figure*}
We finally consider the $\mathrm{Fe}_{\mathrm{Al}}$ defect in AlN, whose ${}^{6}A_1$ ground state extends the comparison to a higher-spin reference.\cite{otis2025strongly} The five singly occupied defect orbitals are shown in Figure~\ref{fig:defect_orbitals_fe}. The target quartet states are dominated by excitations within these open-shell orbitals; the 108-atom B3LYP spin diagnostics are reported in Table~\ref*{tab:aee_comparison} of the Supporting Information, and the 108- and 256-atom energies together with the dilute-limit values and the dominant configurations are reported in Tables~\ref*{tab:fe_aln_excitation_energies} and \ref*{tab:fe_aln_dominant_configurations}.

\begin{figure}[!t]
	\centering
	\includegraphics[width=0.43\textwidth]{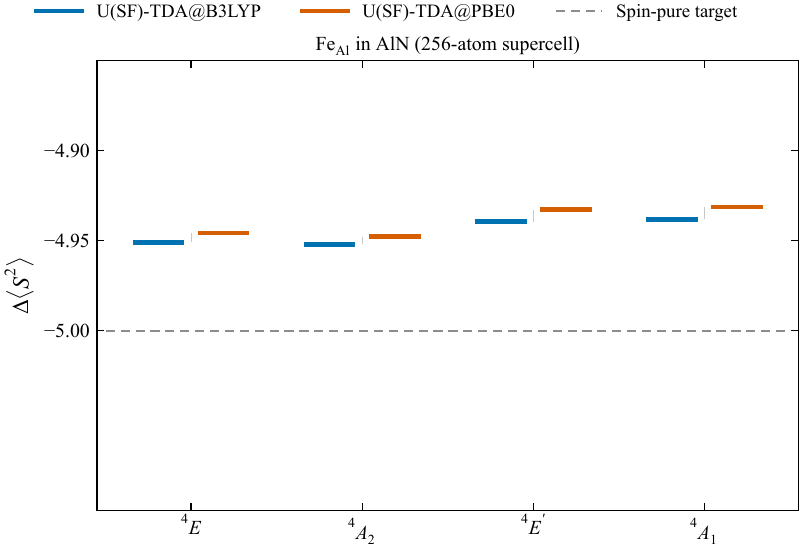}
	\caption{Signed U(SF)-TDA spin diagnostics for the $\mathrm{Fe}_{\mathrm{Al}}$ impurity in AlN (256-atom supercell), in the state order of Table~\ref*{tab:fe_aln_excitation_energies}. The left and right bars of each state are B3LYP (blue) and PBE0 (orange), and the dashed line marks the spin-pure limit of the sextet reference ($-5$ for quartet roots); the plotted range is narrower than in Figure~\ref{fig:spin_contamination_nv}. The values were taken from the full-precision $\langle\hat S^{2}\rangle$ before rounding. X(SF)-TDA is omitted because its spin-adapted states have definite total spin by construction.}
	\label{fig:spin_contamination_fe}
\end{figure}

For the 256-atom supercell, the U(SF)-TDA values of $\Delta\langle\hat S^2\rangle$ ($-4.95$ to $-4.94$ with B3LYP and $-4.95$ to $-4.93$ with PBE0) remain close to the spin-pure sextet-to-quartet limit of $-5$ (Figure~\ref{fig:spin_contamination_fe}). In the dilute limit (extrapolated from the 108- and 256-atom supercells according to Eq.~\eqref{eq:finite_size}), X(SF)-TDA lowers the quartet manifold by approximately 0.09 eV with B3LYP and 0.10 eV with PBE0, preserving the ordering ${}^{4}E<{}^{4}A_2<{}^{4}E^{\prime}<{}^{4}A_1$ (Figure~\ref{fig:fe_periodic_excitation_levels}). The functional dependence is larger: PBE0 raises the excitation energies by 0.23--0.25 eV relative to B3LYP.

For the lowest ${}^{4}E$ state, the X(SF)-TDA dilute-limit energies are 1.17 eV with B3LYP and 1.41 eV with PBE0. The B3LYP result is close to the QDET values of 1.13--1.17 eV and the U(SF)-TDDFT@PBE value of 1.21 eV.\cite{otis2025strongly} The PBE0 result is consistent with the estimated vertical energy of 1.41 eV, obtained by adding the calculated excited-state Franck--Condon shift of 0.11 eV to the experimental ZPL of 1.30 eV.\cite{baur1994determination,otis2025strongly} Spin adaptation improves the PBE0 agreement with this estimate, lowering the energy from 1.50 to 1.41 eV, but increases the B3LYP underestimate from 0.16 to 0.24 eV. Thus, improved spin symmetry does not uniformly improve excitation-energy accuracy; the comparison also depends on the functional and the relaxation correction used to estimate the experimental vertical energy.

\section{Conclusions}

We have extended the Tamm--Dancoff formulation of spin-adapted open-shell
time-dependent density functional theory (X-TDDFT) to $\Gamma$-point periodic
supercells and applied X(SF)-TDA/X-TDA to the vertical excitation energies of
point defects in diamond, 4H-SiC, and AlN. The spin-adaptation corrections were implemented under
periodic boundary conditions together with the multicollinear
exchange--correlation kernel in the spin-flip sector, preserving the target
total-spin symmetry while retaining the Tamm--Dancoff
structure. The correction contains no $\mathbf G=\mathbf 0$ contribution, so
no additional treatment of the Coulomb divergence is required, and periodic
supercells avoid embedded active spaces and cluster termination. The
implementation is available in
XTDDFT.\cite{XTDDFT}

The benchmarks reveal distinct effects of spin adaptation across the defect
systems. For $\mathrm{NV}^{-}$, $\mathrm{SiV}^{0}$, and the neutral $kk$
divacancy, spin adaptation consistently lowers the two lowest singlet
excitation energies, while changes in the triplet excitation energies remain
modest. The resulting low-lying singlet energies generally compare favorably
with available experimental estimates and many-body reference calculations.
For $\mathrm{Cr}^{4+}$, the excitation energies are less affected by spin
adaptation, whereas for $\mathrm{Fe}_{\mathrm{Al}}$ it produces modest shifts
of the quartet manifold without changing the state ordering, demonstrating
its applicability to higher-spin references.

Overall, spin adaptation improves agreement with reference energies for several
low-spin states, although the improvement is not universal and depends on the
functional, the defect, and the state. Moreover, vertical excitation energies
alone do not determine whether a point defect is useful as a qubit, a
spin--photon interface, or a quantum sensor; excited-state relaxation as well
as radiative and nonradiative transitions are equally important. Because
spin-adapted excited states have well-defined total spin, they avoid spurious
spin mixing from spin contamination and provide a clean basis for evaluating
spin--orbit coupling (SOC) and intersystem crossing (ISC). Extending the
present vertical-excitation implementation, the next methodological steps are
therefore:
\begin{itemize}
  \item analytic gradients for periodic X(SF)-TDA, enabling efficient
  excited-state geometry optimization and the calculation of adiabatic
  excitation energies;
  \item SOC matrix elements together with a framework for evaluating ISC rates;
  \item with vibrational information, Franck--Condon factors and phonon-assisted
  transitions;
  \item with suitable nonadiabatic couplings, studies of coupled electronic
  and nuclear dynamics.
\end{itemize}
\section*{Acknowledgment}
This work was supported by the
Innovation Program for Quantum Science and Technology (Grant No. 2023ZD0300200) and
the Fundamental Research Funds for the Central Universities.

\begin{suppinfo}

The Supporting Information contains benchmark calculations for the hydrogen-terminated $\mathrm{NV}^{-}$ cluster models; vertical excitation energies, dilute-limit extrapolations (where applicable), spin diagnostics, and dominant excitation configurations for periodic $\mathrm{NV}^{-}$ and $\mathrm{SiV}^{0}$ in diamond, the $kk$ divacancy and $\mathrm{Cr}^{4+}$ in 4H-SiC, and $\mathrm{Fe}_{\mathrm{Al}}$ in AlN; and the computational setup.

\end{suppinfo}

\bibliography{main}

\providecommand{\latin}[1]{#1}
\makeatletter
\providecommand{\doi}
  {\begingroup\let\do\@makeother\dospecials
  \catcode`\{=1 \catcode`\}=2 \doi@aux}
\providecommand{\doi@aux}[1]{\endgroup\texttt{#1}}
\makeatother
\providecommand*\mcitethebibliography{\thebibliography}
\csname @ifundefined\endcsname{endmcitethebibliography}
  {\let\endmcitethebibliography\endthebibliography}{}
\begin{mcitethebibliography}{67}
\providecommand*\natexlab[1]{#1}
\providecommand*\mciteSetBstSublistMode[1]{}
\providecommand*\mciteSetBstMaxWidthForm[2]{}
\providecommand*\mciteBstWouldAddEndPuncttrue
  {\def\EndOfBibitem{\unskip.}}
\providecommand*\mciteBstWouldAddEndPunctfalse
  {\let\EndOfBibitem\relax}
\providecommand*\mciteSetBstMidEndSepPunct[3]{}
\providecommand*\mciteSetBstSublistLabelBeginEnd[3]{}
\providecommand*\EndOfBibitem{}
\mciteSetBstSublistMode{f}
\mciteSetBstMaxWidthForm{subitem}{(\alph{mcitesubitemcount})}
\mciteSetBstSublistLabelBeginEnd
  {\mcitemaxwidthsubitemform\space}
  {\relax}
  {\relax}

\bibitem[Taylor \latin{et~al.}(2008)Taylor, Cappellaro, Childress, Jiang,
  Budker, Hemmer, Yacoby, Walsworth, and Lukin]{Taylor2008Magnetometer}
Taylor,~J.~M.; Cappellaro,~P.; Childress,~L.; Jiang,~L.; Budker,~D.;
  Hemmer,~P.~R.; Yacoby,~A.; Walsworth,~R.; Lukin,~M.~D. High-Sensitivity
  Diamond Magnetometer with Nanoscale Resolution. \emph{Nat. Phys.}
  \textbf{2008}, \emph{4}, 810--816\relax
\mciteBstWouldAddEndPuncttrue
\mciteSetBstMidEndSepPunct{\mcitedefaultmidpunct}
{\mcitedefaultendpunct}{\mcitedefaultseppunct}\relax
\EndOfBibitem
\bibitem[Doherty \latin{et~al.}(2013)Doherty, Manson, Delaney, Jelezko,
  Wrachtrup, and Hollenberg]{Doherty2013Review}
Doherty,~M.~W.; Manson,~N.~B.; Delaney,~P.; Jelezko,~F.; Wrachtrup,~J.;
  Hollenberg,~L. C.~L. The Nitrogen-Vacancy Colour Centre in Diamond.
  \emph{Phys. Rep.} \textbf{2013}, \emph{528}, 1--45\relax
\mciteBstWouldAddEndPuncttrue
\mciteSetBstMidEndSepPunct{\mcitedefaultmidpunct}
{\mcitedefaultendpunct}{\mcitedefaultseppunct}\relax
\EndOfBibitem
\bibitem[Dreyer \latin{et~al.}(2018)Dreyer, Alkauskas, Lyons, Janotti, and
  Van~de Walle]{Dreyer2018Review}
Dreyer,~C.~E.; Alkauskas,~A.; Lyons,~J.~L.; Janotti,~A.; Van~de Walle,~C.~G.
  First-Principles Calculations of Point Defects for Quantum Technologies.
  \emph{Annu. Rev. Mater. Res.} \textbf{2018}, \emph{48}, 1--26\relax
\mciteBstWouldAddEndPuncttrue
\mciteSetBstMidEndSepPunct{\mcitedefaultmidpunct}
{\mcitedefaultendpunct}{\mcitedefaultseppunct}\relax
\EndOfBibitem
\bibitem[Christle \latin{et~al.}(2015)Christle, Falk, Andrich, Klimov, Hassan,
  Son, Janz{\'e}n, Ohshima, and Awschalom]{Christle2015SiC}
Christle,~D.~J.; Falk,~A.~L.; Andrich,~P.; Klimov,~P.~V.; Hassan,~J.~U.;
  Son,~N.~T.; Janz{\'e}n,~E.; Ohshima,~T.; Awschalom,~D.~D. Isolated Electron
  Spins in Silicon Carbide with Millisecond Coherence Times. \emph{Nat. Mater.}
  \textbf{2015}, \emph{14}, 160--163\relax
\mciteBstWouldAddEndPuncttrue
\mciteSetBstMidEndSepPunct{\mcitedefaultmidpunct}
{\mcitedefaultendpunct}{\mcitedefaultseppunct}\relax
\EndOfBibitem
\bibitem[Goldman \latin{et~al.}(2015)Goldman, Sipahigil, Doherty, Yao, Bennett,
  Markham, Twitchen, Manson, Kubanek, and Lukin]{goldman2015phonon}
Goldman,~M.~L.; Sipahigil,~A.; Doherty,~M.~W.; Yao,~N.~Y.; Bennett,~S.~D.;
  Markham,~M.; Twitchen,~D.~J.; Manson,~N.~B.; Kubanek,~A.; Lukin,~M.~D.
  Phonon-induced population dynamics and intersystem crossing in
  nitrogen-vacancy centers. \emph{Phys. Rev. Lett.} \textbf{2015}, \emph{114},
  145502\relax
\mciteBstWouldAddEndPuncttrue
\mciteSetBstMidEndSepPunct{\mcitedefaultmidpunct}
{\mcitedefaultendpunct}{\mcitedefaultseppunct}\relax
\EndOfBibitem
\bibitem[Jin \latin{et~al.}(2025)Jin, Park, McMillan, Ohm, Barnes, Pingault,
  Egerstrom, Huang, Govoni, Heremans, Awschalom, and Galli]{jin2025intersystem}
Jin,~Y.; Park,~J.; McMillan,~M.~M.; Ohm,~D.~D.; Barnes,~C.; Pingault,~B.;
  Egerstrom,~C.; Huang,~B.; Govoni,~M.; Heremans,~F.~J.; Awschalom,~D.~D.;
  Galli,~G. First-Principles Framework for the Prediction of Intersystem
  Crossing Rates in Spin Defects: The Role of Electron Correlation. \emph{Phys.
  Rev. Lett.} \textbf{2025}, \emph{135}, 036401\relax
\mciteBstWouldAddEndPuncttrue
\mciteSetBstMidEndSepPunct{\mcitedefaultmidpunct}
{\mcitedefaultendpunct}{\mcitedefaultseppunct}\relax
\EndOfBibitem
\bibitem[Bockstedte \latin{et~al.}(2018)Bockstedte, Sch{\"u}tz, Garratt,
  Iv{\'a}dy, and Gali]{bockstedte2018ab}
Bockstedte,~M.; Sch{\"u}tz,~F.; Garratt,~T.; Iv{\'a}dy,~V.; Gali,~A. Ab initio
  description of highly correlated states in defects for realizing quantum
  bits. \emph{npj Quantum Mater.} \textbf{2018}, \emph{3}, 31\relax
\mciteBstWouldAddEndPuncttrue
\mciteSetBstMidEndSepPunct{\mcitedefaultmidpunct}
{\mcitedefaultendpunct}{\mcitedefaultseppunct}\relax
\EndOfBibitem
\bibitem[Jin \latin{et~al.}(2023)Jin, Yu, Govoni, Xu, and
  Galli]{jin2023excited}
Jin,~Y.; Yu,~V. W.-z.; Govoni,~M.; Xu,~A.~C.; Galli,~G. Excited state
  properties of point defects in semiconductors and insulators investigated
  with time-dependent density functional theory. \emph{J. Chem. Theory Comput.}
  \textbf{2023}, \emph{19}, 8689--8705\relax
\mciteBstWouldAddEndPuncttrue
\mciteSetBstMidEndSepPunct{\mcitedefaultmidpunct}
{\mcitedefaultendpunct}{\mcitedefaultseppunct}\relax
\EndOfBibitem
\bibitem[Otis \latin{et~al.}(2025)Otis, Jin, Yu, Chen, Gagliardi, and
  Galli]{otis2025strongly}
Otis,~L.; Jin,~Y.; Yu,~V. W.-z.; Chen,~S.; Gagliardi,~L.; Galli,~G. Strongly
  correlated states of transition metal spin defects: the case of an iron
  impurity in aluminum nitride. \emph{J. Phys. Chem. Lett.} \textbf{2025},
  \emph{16}, 3092--3099\relax
\mciteBstWouldAddEndPuncttrue
\mciteSetBstMidEndSepPunct{\mcitedefaultmidpunct}
{\mcitedefaultendpunct}{\mcitedefaultseppunct}\relax
\EndOfBibitem
\bibitem[Li \latin{et~al.}(2024)Li, Jin, Yu, Yang, and Zhu]{li2024accurate}
Li,~J.; Jin,~Y.; Yu,~J.; Yang,~W.; Zhu,~T. Accurate excitation energies of
  point defects from fast particle--particle random phase approximation
  calculations. \emph{J. Phys. Chem. Lett.} \textbf{2024}, \emph{15},
  2757--2764\relax
\mciteBstWouldAddEndPuncttrue
\mciteSetBstMidEndSepPunct{\mcitedefaultmidpunct}
{\mcitedefaultendpunct}{\mcitedefaultseppunct}\relax
\EndOfBibitem
\bibitem[Lutz \latin{et~al.}(2018)Lutz, Duan, and Burggraf]{Lutz2018EOMCC}
Lutz,~J.~J.; Duan,~X.~F.; Burggraf,~L.~W. Semiconductor Color-Center Structure
  and Excitation Spectra: Equation-of-Motion Coupled-Cluster Description of
  Vacancy and Transition-Metal Defect Photoluminescence. \emph{Phys. Rev. B}
  \textbf{2018}, \emph{97}, 115108\relax
\mciteBstWouldAddEndPuncttrue
\mciteSetBstMidEndSepPunct{\mcitedefaultmidpunct}
{\mcitedefaultendpunct}{\mcitedefaultseppunct}\relax
\EndOfBibitem
\bibitem[Benedek \latin{et~al.}(2025)Benedek, Ganyecz, Pershin, Iv{\'a}dy, and
  Barcza]{benedek2025accurate}
Benedek,~Z.; Ganyecz,~{\'A}.; Pershin,~A.; Iv{\'a}dy,~V.; Barcza,~G. Accurate
  and convergent energetics of color centers by wavefunction theory. \emph{npj
  Comput. Mater.} \textbf{2025}, \emph{11}, 346\relax
\mciteBstWouldAddEndPuncttrue
\mciteSetBstMidEndSepPunct{\mcitedefaultmidpunct}
{\mcitedefaultendpunct}{\mcitedefaultseppunct}\relax
\EndOfBibitem
\bibitem[Jones and Gunnarsson(1989)Jones, and Gunnarsson]{Jones1989}
Jones,~R.~O.; Gunnarsson,~O. The Density Functional Formalism, Its Applications
  and Prospects. \emph{Rev. Mod. Phys.} \textbf{1989}, \emph{61},
  689--746\relax
\mciteBstWouldAddEndPuncttrue
\mciteSetBstMidEndSepPunct{\mcitedefaultmidpunct}
{\mcitedefaultendpunct}{\mcitedefaultseppunct}\relax
\EndOfBibitem
\bibitem[Gali \latin{et~al.}(2009)Gali, Janz{\'e}n, De{\'a}k, Kresse, and
  Kaxiras]{Gali2009}
Gali,~{\'A}.; Janz{\'e}n,~E.; De{\'a}k,~P.; Kresse,~G.; Kaxiras,~E. Theory of
  Spin-Conserving Excitation of the $\mathrm{N}\text{-}\mathrm{V}^{-}$ Center
  in Diamond. \emph{Phys. Rev. Lett.} \textbf{2009}, \emph{103}, 186404\relax
\mciteBstWouldAddEndPuncttrue
\mciteSetBstMidEndSepPunct{\mcitedefaultmidpunct}
{\mcitedefaultendpunct}{\mcitedefaultseppunct}\relax
\EndOfBibitem
\bibitem[Gali(2023)]{Gali2023Review}
Gali,~{\'A}. Recent Advances in the Ab Initio Theory of Solid-State Defect
  Qubits. \emph{Nanophotonics} \textbf{2023}, \emph{12}, 359--397\relax
\mciteBstWouldAddEndPuncttrue
\mciteSetBstMidEndSepPunct{\mcitedefaultmidpunct}
{\mcitedefaultendpunct}{\mcitedefaultseppunct}\relax
\EndOfBibitem
\bibitem[Alkauskas \latin{et~al.}(2014)Alkauskas, Buckley, Awschalom, and
  Van~de Walle]{Alkauskas2014}
Alkauskas,~A.; Buckley,~B.~B.; Awschalom,~D.~D.; Van~de Walle,~C.~G.
  First-Principles Theory of the Luminescence Lineshape for the Triplet
  Transition in Diamond {NV} Centres. \emph{New J. Phys.} \textbf{2014},
  \emph{16}, 073026\relax
\mciteBstWouldAddEndPuncttrue
\mciteSetBstMidEndSepPunct{\mcitedefaultmidpunct}
{\mcitedefaultendpunct}{\mcitedefaultseppunct}\relax
\EndOfBibitem
\bibitem[Jin \latin{et~al.}(2021)Jin, Govoni, Wolfowicz, Sullivan, Heremans,
  Awschalom, and Galli]{jin2021photoluminescence}
Jin,~Y.; Govoni,~M.; Wolfowicz,~G.; Sullivan,~S.~E.; Heremans,~F.~J.;
  Awschalom,~D.~D.; Galli,~G. Photoluminescence spectra of point defects in
  semiconductors: Validation of first-principles calculations. \emph{Phys. Rev.
  Mater.} \textbf{2021}, \emph{5}, 084603\relax
\mciteBstWouldAddEndPuncttrue
\mciteSetBstMidEndSepPunct{\mcitedefaultmidpunct}
{\mcitedefaultendpunct}{\mcitedefaultseppunct}\relax
\EndOfBibitem
\bibitem[Ma \latin{et~al.}(2010)Ma, Rohlfing, and Gali]{ma2010excited}
Ma,~Y.; Rohlfing,~M.; Gali,~A. Excited states of the negatively charged
  nitrogen-vacancy color center in diamond. \emph{Phys. Rev. B} \textbf{2010},
  \emph{81}, 041204\relax
\mciteBstWouldAddEndPuncttrue
\mciteSetBstMidEndSepPunct{\mcitedefaultmidpunct}
{\mcitedefaultendpunct}{\mcitedefaultseppunct}\relax
\EndOfBibitem
\bibitem[Kleiner \latin{et~al.}(2025)Kleiner, Joshi, Joshi, Lee, Hampel,
  R{\"o}sner, Dreyer, and Wagner]{kleiner2025quantum}
Kleiner,~K.~G.; Joshi,~S.; Joshi,~R.; Lee,~W.; Hampel,~A.; R{\"o}sner,~M.;
  Dreyer,~C.~E.; Wagner,~L.~K. Quantum Monte Carlo assessment of embedding for
  strongly correlated defects: interplay between mean-field starting point and
  interactions. arXiv:2505.00845v2 [cond-mat.str-el], 2025;
  \url{https://arxiv.org/abs/2505.00845v2}\relax
\mciteBstWouldAddEndPuncttrue
\mciteSetBstMidEndSepPunct{\mcitedefaultmidpunct}
{\mcitedefaultendpunct}{\mcitedefaultseppunct}\relax
\EndOfBibitem
\bibitem[Muechler \latin{et~al.}(2022)Muechler, Badrtdinov, Hampel, Cano,
  R{\"o}sner, and Dreyer]{Muechler2022}
Muechler,~L.; Badrtdinov,~D.~I.; Hampel,~A.; Cano,~J.; R{\"o}sner,~M.;
  Dreyer,~C.~E. Quantum Embedding Methods for Correlated Excited States of
  Point Defects: Case Studies and Challenges. \emph{Phys. Rev. B}
  \textbf{2022}, \emph{105}, 235104\relax
\mciteBstWouldAddEndPuncttrue
\mciteSetBstMidEndSepPunct{\mcitedefaultmidpunct}
{\mcitedefaultendpunct}{\mcitedefaultseppunct}\relax
\EndOfBibitem
\bibitem[Pf{\"a}ffle \latin{et~al.}(2021)Pf{\"a}ffle, Antonov, Wrachtrup, and
  Bester]{Pfaffle2021}
Pf{\"a}ffle,~W.; Antonov,~D.; Wrachtrup,~J.; Bester,~G. Screened Configuration
  Interaction Method for Open-Shell Excited States Applied to {NV} Centers.
  \emph{Phys. Rev. B} \textbf{2021}, \emph{104}, 104105\relax
\mciteBstWouldAddEndPuncttrue
\mciteSetBstMidEndSepPunct{\mcitedefaultmidpunct}
{\mcitedefaultendpunct}{\mcitedefaultseppunct}\relax
\EndOfBibitem
\bibitem[Ma \latin{et~al.}(2021)Ma, Sheng, Govoni, and Galli]{ma2021quantum}
Ma,~H.; Sheng,~N.; Govoni,~M.; Galli,~G. Quantum embedding theory for strongly
  correlated states in materials. \emph{J. Chem. Theory Comput.} \textbf{2021},
  \emph{17}, 2116--2125\relax
\mciteBstWouldAddEndPuncttrue
\mciteSetBstMidEndSepPunct{\mcitedefaultmidpunct}
{\mcitedefaultendpunct}{\mcitedefaultseppunct}\relax
\EndOfBibitem
\bibitem[Sheng \latin{et~al.}(2022)Sheng, Vorwerk, Govoni, and
  Galli]{sheng2022green}
Sheng,~N.; Vorwerk,~C.; Govoni,~M.; Galli,~G. Green's function formulation of
  quantum defect embedding theory. \emph{J. Chem. Theory Comput.}
  \textbf{2022}, \emph{18}, 3512--3522\relax
\mciteBstWouldAddEndPuncttrue
\mciteSetBstMidEndSepPunct{\mcitedefaultmidpunct}
{\mcitedefaultendpunct}{\mcitedefaultseppunct}\relax
\EndOfBibitem
\bibitem[Chen \latin{et~al.}(2025)Chen, Yu, Jin, Govoni, and
  Galli]{chen2025advances}
Chen,~S.; Yu,~V. W.-z.; Jin,~Y.; Govoni,~M.; Galli,~G. Advances in Quantum
  Defect Embedding Theory. \emph{J. Chem. Theory Comput.} \textbf{2025},
  \emph{21}, 7797--7812\relax
\mciteBstWouldAddEndPuncttrue
\mciteSetBstMidEndSepPunct{\mcitedefaultmidpunct}
{\mcitedefaultendpunct}{\mcitedefaultseppunct}\relax
\EndOfBibitem
\bibitem[Mitra \latin{et~al.}(2021)Mitra, Pham, Pandharkar, Hermes, and
  Gagliardi]{mitra2021excited}
Mitra,~A.; Pham,~H.~Q.; Pandharkar,~R.; Hermes,~M.~R.; Gagliardi,~L. Excited
  states of crystalline point defects with multireference density matrix
  embedding theory. \emph{J. Phys. Chem. Lett.} \textbf{2021}, \emph{12},
  11688--11694\relax
\mciteBstWouldAddEndPuncttrue
\mciteSetBstMidEndSepPunct{\mcitedefaultmidpunct}
{\mcitedefaultendpunct}{\mcitedefaultseppunct}\relax
\EndOfBibitem
\bibitem[Haldar \latin{et~al.}(2023)Haldar, Mitra, Hermes, and
  Gagliardi]{haldar2023local}
Haldar,~S.; Mitra,~A.; Hermes,~M.~R.; Gagliardi,~L. Local excitations of a
  charged nitrogen vacancy in diamond with multireference density matrix
  embedding theory. \emph{J. Phys. Chem. Lett.} \textbf{2023}, \emph{14},
  4273--4280\relax
\mciteBstWouldAddEndPuncttrue
\mciteSetBstMidEndSepPunct{\mcitedefaultmidpunct}
{\mcitedefaultendpunct}{\mcitedefaultseppunct}\relax
\EndOfBibitem
\bibitem[Li \latin{et~al.}(2024)Li, Jin, Yu, Yang, and Zhu]{Li2024ppRPA}
Li,~J.; Jin,~Y.; Yu,~J.; Yang,~W.; Zhu,~T. Particle--Particle Random Phase
  Approximation for Predicting Correlated Excited States of Point Defects.
  \emph{J. Chem. Theory Comput.} \textbf{2024}, \emph{20}, 7979--7989\relax
\mciteBstWouldAddEndPuncttrue
\mciteSetBstMidEndSepPunct{\mcitedefaultmidpunct}
{\mcitedefaultendpunct}{\mcitedefaultseppunct}\relax
\EndOfBibitem
\bibitem[Shao \latin{et~al.}(2003)Shao, Head-Gordon, and
  Krylov]{Shao2003SFTDDFT}
Shao,~Y.; Head-Gordon,~M.; Krylov,~A.~I. The Spin--Flip Approach within
  Time-Dependent Density Functional Theory: Theory and Applications to
  Diradicals. \emph{J. Chem. Phys.} \textbf{2003}, \emph{118}, 4807--4818\relax
\mciteBstWouldAddEndPuncttrue
\mciteSetBstMidEndSepPunct{\mcitedefaultmidpunct}
{\mcitedefaultendpunct}{\mcitedefaultseppunct}\relax
\EndOfBibitem
\bibitem[Li \latin{et~al.}(2011)Li, Liu, Zhang, and Suo]{Li2011STDDFFII}
Li,~Z.; Liu,~W.; Zhang,~Y.; Suo,~B. Spin-Adapted Open-Shell Time-Dependent
  Density Functional Theory. II. Theory and Pilot Application. \emph{J. Chem.
  Phys.} \textbf{2011}, \emph{134}, 134101\relax
\mciteBstWouldAddEndPuncttrue
\mciteSetBstMidEndSepPunct{\mcitedefaultmidpunct}
{\mcitedefaultendpunct}{\mcitedefaultseppunct}\relax
\EndOfBibitem
\bibitem[Li and Liu(2012)Li, and Liu]{Li2012SFTDDFT}
Li,~Z.; Liu,~W. Theoretical and Numerical Assessments of Spin-Flip
  Time-Dependent Density Functional Theory. \emph{J. Chem. Phys.}
  \textbf{2012}, \emph{136}, 024107\relax
\mciteBstWouldAddEndPuncttrue
\mciteSetBstMidEndSepPunct{\mcitedefaultmidpunct}
{\mcitedefaultendpunct}{\mcitedefaultseppunct}\relax
\EndOfBibitem
\bibitem[Zhao and Li(2026)Zhao, and Li]{Zhao2026XSFTDA}
Zhao,~H.; Li,~Z. Spin-Adapted Open-Shell Time-Dependent Density Functional
  Theory: Towards a Simple and Accurate Method for Spin-Flip-Down Excitations.
  \emph{Mol. Phys.} \textbf{2026}, e2631735\relax
\mciteBstWouldAddEndPuncttrue
\mciteSetBstMidEndSepPunct{\mcitedefaultmidpunct}
{\mcitedefaultendpunct}{\mcitedefaultseppunct}\relax
\EndOfBibitem
\bibitem[Li and Liu(2010)Li, and Liu]{Li2010SRPA}
Li,~Z.; Liu,~W. Spin-Adapted Open-Shell Random Phase Approximation and
  Time-Dependent Density Functional Theory. I. Theory. \emph{J. Chem. Phys.}
  \textbf{2010}, \emph{133}, 064106\relax
\mciteBstWouldAddEndPuncttrue
\mciteSetBstMidEndSepPunct{\mcitedefaultmidpunct}
{\mcitedefaultendpunct}{\mcitedefaultseppunct}\relax
\EndOfBibitem
\bibitem[Li and Liu(2011)Li, and Liu]{Li2011XTDDFT}
Li,~Z.; Liu,~W. Spin-Adapted Open-Shell Time-Dependent Density Functional
  Theory. III. An Even Better and Simpler Formulation. \emph{J. Chem. Phys.}
  \textbf{2011}, \emph{135}, 194106\relax
\mciteBstWouldAddEndPuncttrue
\mciteSetBstMidEndSepPunct{\mcitedefaultmidpunct}
{\mcitedefaultendpunct}{\mcitedefaultseppunct}\relax
\EndOfBibitem
\bibitem[Pu \latin{et~al.}(2023)Pu, Li, Zhang, Jiang, Gao, Xiao, Sun, Zhang,
  and Shao]{Pu2023NoncollinearDFT}
Pu,~Z.; Li,~H.; Zhang,~N.; Jiang,~H.; Gao,~Y.; Xiao,~Y.; Sun,~Q.; Zhang,~Y.;
  Shao,~S. Noncollinear Density Functional Theory. \emph{Phys. Rev. Res.}
  \textbf{2023}, \emph{5}, 013036\relax
\mciteBstWouldAddEndPuncttrue
\mciteSetBstMidEndSepPunct{\mcitedefaultmidpunct}
{\mcitedefaultendpunct}{\mcitedefaultseppunct}\relax
\EndOfBibitem
\bibitem[Li \latin{et~al.}(2023)Li, Pu, Sun, Gao, and
  Xiao]{Li2023Multicollinear}
Li,~H.; Pu,~Z.; Sun,~Q.; Gao,~Y.~Q.; Xiao,~Y. Noncollinear and Spin-Flip
  {TDDFT} in Multicollinear Approach. \emph{J. Chem. Theory Comput.}
  \textbf{2023}, \emph{19}, 2270--2281\relax
\mciteBstWouldAddEndPuncttrue
\mciteSetBstMidEndSepPunct{\mcitedefaultmidpunct}
{\mcitedefaultendpunct}{\mcitedefaultseppunct}\relax
\EndOfBibitem
\bibitem[Ma \latin{et~al.}(2020)Ma, Govoni, and Galli]{ma2020quantum}
Ma,~H.; Govoni,~M.; Galli,~G. Quantum simulations of materials on near-term
  quantum computers. \emph{npj Comput. Mater.} \textbf{2020}, \emph{6},
  85\relax
\mciteBstWouldAddEndPuncttrue
\mciteSetBstMidEndSepPunct{\mcitedefaultmidpunct}
{\mcitedefaultendpunct}{\mcitedefaultseppunct}\relax
\EndOfBibitem
\bibitem[Runge and Gross(1984)Runge, and Gross]{Runge1984TDDFT}
Runge,~E.; Gross,~E. K.~U. Density-Functional Theory for Time-Dependent
  Systems. \emph{Phys. Rev. Lett.} \textbf{1984}, \emph{52}, 997--1000\relax
\mciteBstWouldAddEndPuncttrue
\mciteSetBstMidEndSepPunct{\mcitedefaultmidpunct}
{\mcitedefaultendpunct}{\mcitedefaultseppunct}\relax
\EndOfBibitem
\bibitem[Casida(1995)]{Casida1995TDDFT}
Casida,~M.~E. In \emph{Recent Advances in Density Functional Methods};
  Chong,~D.~P., Ed.; World Scientific: Singapore, 1995; Vol.~1; pp
  155--192\relax
\mciteBstWouldAddEndPuncttrue
\mciteSetBstMidEndSepPunct{\mcitedefaultmidpunct}
{\mcitedefaultendpunct}{\mcitedefaultseppunct}\relax
\EndOfBibitem
\bibitem[Wang and Ziegler(2004)Wang, and Ziegler]{Wang2004Noncollinear}
Wang,~F.; Ziegler,~T. Time-Dependent Density Functional Theory Based on a
  Noncollinear Formulation of the Exchange-Correlation Potential. \emph{J.
  Chem. Phys.} \textbf{2004}, \emph{121}, 12191--12196\relax
\mciteBstWouldAddEndPuncttrue
\mciteSetBstMidEndSepPunct{\mcitedefaultmidpunct}
{\mcitedefaultendpunct}{\mcitedefaultseppunct}\relax
\EndOfBibitem
\bibitem[Dancoff(1950)]{Dancoff1950TDA}
Dancoff,~S.~M. Non-Adiabatic Meson Theory of Nuclear Forces. \emph{Phys. Rev.}
  \textbf{1950}, \emph{78}, 382--385\relax
\mciteBstWouldAddEndPuncttrue
\mciteSetBstMidEndSepPunct{\mcitedefaultmidpunct}
{\mcitedefaultendpunct}{\mcitedefaultseppunct}\relax
\EndOfBibitem
\bibitem[Hirata and Head-Gordon(1999)Hirata, and Head-Gordon]{Hirata1999TDA}
Hirata,~S.; Head-Gordon,~M. Time-Dependent Density Functional Theory within the
  Tamm--Dancoff Approximation. \emph{Chem. Phys. Lett.} \textbf{1999},
  \emph{314}, 291--299\relax
\mciteBstWouldAddEndPuncttrue
\mciteSetBstMidEndSepPunct{\mcitedefaultmidpunct}
{\mcitedefaultendpunct}{\mcitedefaultseppunct}\relax
\EndOfBibitem
\bibitem[Pauncz(1979)]{1979Spin}
Pauncz,~R. \emph{Spin Eigenfunctions: Construction and Use}; Plenum Press: New
  York, 1979\relax
\mciteBstWouldAddEndPuncttrue
\mciteSetBstMidEndSepPunct{\mcitedefaultmidpunct}
{\mcitedefaultendpunct}{\mcitedefaultseppunct}\relax
\EndOfBibitem
\bibitem[Zhao \latin{et~al.}(2026)Zhao, Wang, Huang, Xiao, and
  Li]{Zhao2026MCOL}
Zhao,~H.; Wang,~H.; Huang,~L.; Xiao,~Y.; Li,~Z. Spin-Adapted Spin-Flip
  Tamm--Dancoff Approximation ({XSF-TDA}) for Singlet--Triplet Gaps in
  {MR-TADF} and {INVEST} Emitters. arXiv:2610.29460 [physics.chem-ph], 2026;
  \url{https://arxiv.org/abs/2610.29460}\relax
\mciteBstWouldAddEndPuncttrue
\mciteSetBstMidEndSepPunct{\mcitedefaultmidpunct}
{\mcitedefaultendpunct}{\mcitedefaultseppunct}\relax
\EndOfBibitem
\bibitem[Paier \latin{et~al.}(2005)Paier, Hirschl, Marsman, and
  Kresse]{Paier2005PBEPlaneWave}
Paier,~J.; Hirschl,~R.; Marsman,~M.; Kresse,~G. The {Perdew--Burke--Ernzerhof}
  Exchange-Correlation Functional Applied to the {G2-1} Test Set Using a
  Plane-Wave Basis Set. \emph{J. Chem. Phys.} \textbf{2005}, \emph{122},
  234102\relax
\mciteBstWouldAddEndPuncttrue
\mciteSetBstMidEndSepPunct{\mcitedefaultmidpunct}
{\mcitedefaultendpunct}{\mcitedefaultseppunct}\relax
\EndOfBibitem
\bibitem[Broqvist \latin{et~al.}(2009)Broqvist, Alkauskas, and
  Pasquarello]{Broqvist2009Singularity}
Broqvist,~P.; Alkauskas,~A.; Pasquarello,~A. Hybrid-Functional Calculations
  with Plane-Wave Basis Sets: Effect of Singularity Correction on Total
  Energies, Energy Eigenvalues, and Defect Energy Levels. \emph{Phys. Rev. B}
  \textbf{2009}, \emph{80}, 085114\relax
\mciteBstWouldAddEndPuncttrue
\mciteSetBstMidEndSepPunct{\mcitedefaultmidpunct}
{\mcitedefaultendpunct}{\mcitedefaultseppunct}\relax
\EndOfBibitem
\bibitem[{Quantum Chemistry Group, Beijing Normal University.}(2026)]{XTDDFT}
{Quantum Chemistry Group, Beijing Normal University.} {XTDDFT}.
  \url{https://github.com/Quantum-Chemistry-Group-BNU/XTDDFT}, 2026; GitHub
  repository, accessed December 31, 2026\relax
\mciteBstWouldAddEndPuncttrue
\mciteSetBstMidEndSepPunct{\mcitedefaultmidpunct}
{\mcitedefaultendpunct}{\mcitedefaultseppunct}\relax
\EndOfBibitem
\bibitem[Sun \latin{et~al.}(2018)Sun, Berkelbach, Blunt, Booth, Guo, Li, Liu,
  McClain, Sayfutyarova, Sharma, Wouters, and Chan]{Sun2018PySCF}
Sun,~Q.; Berkelbach,~T.~C.; Blunt,~N.~S.; Booth,~G.~H.; Guo,~S.; Li,~Z.;
  Liu,~J.; McClain,~J.~D.; Sayfutyarova,~E.~R.; Sharma,~S.; Wouters,~S.;
  Chan,~G. K.-L. {PySCF}: The Python-Based Simulations of Chemistry Framework.
  \emph{Wiley Interdiscip. Rev.: Comput. Mol. Sci.} \textbf{2018}, \emph{8},
  e1340\relax
\mciteBstWouldAddEndPuncttrue
\mciteSetBstMidEndSepPunct{\mcitedefaultmidpunct}
{\mcitedefaultendpunct}{\mcitedefaultseppunct}\relax
\EndOfBibitem
\bibitem[Sun \latin{et~al.}(2020)Sun, Zhang, Banerjee, Bao, Barbry, Blunt,
  Bogdanov, Booth, Chen, Cui, Eriksen, Gao, Guo, Hermann, Hermes, Koh, Koval,
  Lehtola, Li, Liu, Mardirossian, McClain, Motta, Mussard, Pham, Pulkin,
  Purwanto, Robinson, Ronca, Sayfutyarova, Scheurer, Schurkus, Smith, Sun, Sun,
  Upadhyay, Wagner, Wang, White, Whitfield, Williamson, Wouters, Yang, Yu, Zhu,
  Berkelbach, Sharma, Sokolov, and Chan]{Sun2020PySCF}
Sun,~Q.; Zhang,~X.; Banerjee,~S.; Bao,~P.; Barbry,~M.; Blunt,~N.~S.;
  Bogdanov,~N.~A.; Booth,~G.~H.; Chen,~J.; Cui,~Z.-H.; Eriksen,~J.~J.; Gao,~Y.;
  Guo,~S.; Hermann,~J.; Hermes,~M.~R.; Koh,~K.; Koval,~P.; Lehtola,~S.; Li,~Z.;
  Liu,~J.; Mardirossian,~N.; McClain,~J.~D.; Motta,~M.; Mussard,~B.;
  Pham,~H.~Q.; Pulkin,~A.; Purwanto,~W.; Robinson,~P.~J.; Ronca,~E.;
  Sayfutyarova,~E.; Scheurer,~M.; Schurkus,~H.~F.; Smith,~J. E.~T.; Sun,~C.;
  Sun,~S.-N.; Upadhyay,~S.; Wagner,~L.~K.; Wang,~X.; White,~A.;
  Whitfield,~J.~D.; Williamson,~M.~J.; Wouters,~S.; Yang,~J.; Yu,~J.~M.;
  Zhu,~T.; Berkelbach,~T.~C.; Sharma,~S.; Sokolov,~A.; Chan,~G. K.-L. Recent
  Developments in the {PySCF} Program Package. \emph{J. Chem. Phys.}
  \textbf{2020}, \emph{153}, 024109\relax
\mciteBstWouldAddEndPuncttrue
\mciteSetBstMidEndSepPunct{\mcitedefaultmidpunct}
{\mcitedefaultendpunct}{\mcitedefaultseppunct}\relax
\EndOfBibitem
\bibitem[Li \latin{et~al.}(2025)Li, Sun, Zhang, and Chan]{Li2025GPU4PySCF}
Li,~R.; Sun,~Q.; Zhang,~X.; Chan,~G. K.-L. Introducing {GPU} Acceleration into
  the Python-Based Simulations of Chemistry Framework. \emph{J. Phys. Chem. A}
  \textbf{2025}, \emph{129}, 1459--1468\relax
\mciteBstWouldAddEndPuncttrue
\mciteSetBstMidEndSepPunct{\mcitedefaultmidpunct}
{\mcitedefaultendpunct}{\mcitedefaultseppunct}\relax
\EndOfBibitem
\bibitem[Becke(1993)]{Becke1993B3LYP}
Becke,~A.~D. Density-Functional Thermochemistry. III. The Role of Exact
  Exchange. \emph{J. Chem. Phys.} \textbf{1993}, \emph{98}, 5648--5652\relax
\mciteBstWouldAddEndPuncttrue
\mciteSetBstMidEndSepPunct{\mcitedefaultmidpunct}
{\mcitedefaultendpunct}{\mcitedefaultseppunct}\relax
\EndOfBibitem
\bibitem[Lee \latin{et~al.}(1988)Lee, Yang, and Parr]{Lee1988LYP}
Lee,~C.; Yang,~W.; Parr,~R.~G. Development of the Colle-Salvetti
  Correlation-Energy Formula into a Functional of the Electron Density.
  \emph{Phys. Rev. B} \textbf{1988}, \emph{37}, 785--789\relax
\mciteBstWouldAddEndPuncttrue
\mciteSetBstMidEndSepPunct{\mcitedefaultmidpunct}
{\mcitedefaultendpunct}{\mcitedefaultseppunct}\relax
\EndOfBibitem
\bibitem[Stephens \latin{et~al.}(1994)Stephens, Devlin, Chabalowski, and
  Frisch]{Stephens1994B3LYP}
Stephens,~P.~J.; Devlin,~F.~J.; Chabalowski,~C.~F.; Frisch,~M.~J. Ab Initio
  Calculation of Vibrational Absorption and Circular Dichroism Spectra Using
  Density Functional Force Fields. \emph{J. Phys. Chem.} \textbf{1994},
  \emph{98}, 11623--11627\relax
\mciteBstWouldAddEndPuncttrue
\mciteSetBstMidEndSepPunct{\mcitedefaultmidpunct}
{\mcitedefaultendpunct}{\mcitedefaultseppunct}\relax
\EndOfBibitem
\bibitem[Perdew \latin{et~al.}(1996)Perdew, Burke, and
  Ernzerhof]{Perdew1996PBE}
Perdew,~J.~P.; Burke,~K.; Ernzerhof,~M. Generalized Gradient Approximation Made
  Simple. \emph{Phys. Rev. Lett.} \textbf{1996}, \emph{77}, 3865--3868\relax
\mciteBstWouldAddEndPuncttrue
\mciteSetBstMidEndSepPunct{\mcitedefaultmidpunct}
{\mcitedefaultendpunct}{\mcitedefaultseppunct}\relax
\EndOfBibitem
\bibitem[Adamo and Barone(1999)Adamo, and Barone]{Adamo1999PBE0}
Adamo,~C.; Barone,~V. Toward Reliable Density Functional Methods without
  Adjustable Parameters: The {PBE0} Model. \emph{J. Chem. Phys.} \textbf{1999},
  \emph{110}, 6158--6170\relax
\mciteBstWouldAddEndPuncttrue
\mciteSetBstMidEndSepPunct{\mcitedefaultmidpunct}
{\mcitedefaultendpunct}{\mcitedefaultseppunct}\relax
\EndOfBibitem
\bibitem[Weigend and Ahlrichs(2005)Weigend, and Ahlrichs]{Weigend2005def2}
Weigend,~F.; Ahlrichs,~R. Balanced Basis Sets of Split Valence, Triple Zeta
  Valence and Quadruple Zeta Valence Quality for H to Rn: Design and Assessment
  of Accuracy. \emph{Phys. Chem. Chem. Phys.} \textbf{2005}, \emph{7},
  3297--3305\relax
\mciteBstWouldAddEndPuncttrue
\mciteSetBstMidEndSepPunct{\mcitedefaultmidpunct}
{\mcitedefaultendpunct}{\mcitedefaultseppunct}\relax
\EndOfBibitem
\bibitem[Dunning(1989)]{Dunning1989ccpVDZ}
Dunning,~T.~H. Gaussian Basis Sets for Use in Correlated Molecular
  Calculations. I. The Atoms Boron through Neon and Hydrogen. \emph{J. Chem.
  Phys.} \textbf{1989}, \emph{90}, 1007--1023\relax
\mciteBstWouldAddEndPuncttrue
\mciteSetBstMidEndSepPunct{\mcitedefaultmidpunct}
{\mcitedefaultendpunct}{\mcitedefaultseppunct}\relax
\EndOfBibitem
\bibitem[Davies and Hamer(1976)Davies, and Hamer]{davies1976optical}
Davies,~G.; Hamer,~M.~F. Optical studies of the 1.945 {eV} vibronic band in
  diamond. \emph{Proc. R. Soc. Lond. A} \textbf{1976}, \emph{348},
  285--298\relax
\mciteBstWouldAddEndPuncttrue
\mciteSetBstMidEndSepPunct{\mcitedefaultmidpunct}
{\mcitedefaultendpunct}{\mcitedefaultseppunct}\relax
\EndOfBibitem
\bibitem[Kehayias \latin{et~al.}(2013)Kehayias, Doherty, English, Fischer,
  Jarmola, Jensen, Leefer, Hemmer, Manson, and Budker]{kehayias2013infrared}
Kehayias,~P.; Doherty,~M.~W.; English,~D.; Fischer,~R.; Jarmola,~A.;
  Jensen,~K.; Leefer,~N.; Hemmer,~P.; Manson,~N.~B.; Budker,~D. Infrared
  absorption band and vibronic structure of the nitrogen-vacancy center in
  diamond. \emph{Phys. Rev. B} \textbf{2013}, \emph{88}, 165202\relax
\mciteBstWouldAddEndPuncttrue
\mciteSetBstMidEndSepPunct{\mcitedefaultmidpunct}
{\mcitedefaultendpunct}{\mcitedefaultseppunct}\relax
\EndOfBibitem
\bibitem[Goldman \latin{et~al.}(2015)Goldman, Doherty, Sipahigil, Yao, Bennett,
  Manson, Kubanek, and Lukin]{Goldman2015PRB}
Goldman,~M.~L.; Doherty,~M.~W.; Sipahigil,~A.; Yao,~N.~Y.; Bennett,~S.~D.;
  Manson,~N.~B.; Kubanek,~A.; Lukin,~M.~D. State-Selective Intersystem Crossing
  in Nitrogen-Vacancy Centers. \emph{Phys. Rev. B} \textbf{2015}, \emph{91},
  165201\relax
\mciteBstWouldAddEndPuncttrue
\mciteSetBstMidEndSepPunct{\mcitedefaultmidpunct}
{\mcitedefaultendpunct}{\mcitedefaultseppunct}\relax
\EndOfBibitem
\bibitem[Goldman \latin{et~al.}(2017)Goldman, Doherty, Sipahigil, Yao, Bennett,
  Manson, Kubanek, and Lukin]{Goldman2017Erratum}
Goldman,~M.~L.; Doherty,~M.~W.; Sipahigil,~A.; Yao,~N.~Y.; Bennett,~S.~D.;
  Manson,~N.~B.; Kubanek,~A.; Lukin,~M.~D. Erratum: State-Selective Intersystem
  Crossing in Nitrogen-Vacancy Centers [{Phys. Rev. B} 91, 165201 (2015)].
  \emph{Phys. Rev. B} \textbf{2017}, \emph{96}, 039905\relax
\mciteBstWouldAddEndPuncttrue
\mciteSetBstMidEndSepPunct{\mcitedefaultmidpunct}
{\mcitedefaultendpunct}{\mcitedefaultseppunct}\relax
\EndOfBibitem
\bibitem[Luu \latin{et~al.}(2024)Luu, Tayefeh~Younesi, and
  Ulbricht]{luu2024nitrogen}
Luu,~M.~T.; Tayefeh~Younesi,~A.; Ulbricht,~R. Nitrogen-vacancy centers in
  diamond: discovery of additional electronic states. \emph{Mater. Quantum
  Technol.} \textbf{2024}, \emph{4}, 035201\relax
\mciteBstWouldAddEndPuncttrue
\mciteSetBstMidEndSepPunct{\mcitedefaultmidpunct}
{\mcitedefaultendpunct}{\mcitedefaultseppunct}\relax
\EndOfBibitem
\bibitem[Sun \latin{et~al.}(2017)Sun, Berkelbach, McClain, and
  Chan]{Sun2017MDF}
Sun,~Q.; Berkelbach,~T.~C.; McClain,~J.~D.; Chan,~G. K.-L. Gaussian and
  Plane-Wave Mixed Density Fitting for Periodic Systems. \emph{J. Chem. Phys.}
  \textbf{2017}, \emph{147}, 164119\relax
\mciteBstWouldAddEndPuncttrue
\mciteSetBstMidEndSepPunct{\mcitedefaultmidpunct}
{\mcitedefaultendpunct}{\mcitedefaultseppunct}\relax
\EndOfBibitem
\bibitem[Ye and Berkelbach(2021)Ye, and Berkelbach]{Ye2021RSGDF}
Ye,~H.-Z.; Berkelbach,~T.~C. Fast Periodic Gaussian Density Fitting by Range
  Separation. \emph{J. Chem. Phys.} \textbf{2021}, \emph{154}, 131104\relax
\mciteBstWouldAddEndPuncttrue
\mciteSetBstMidEndSepPunct{\mcitedefaultmidpunct}
{\mcitedefaultendpunct}{\mcitedefaultseppunct}\relax
\EndOfBibitem
\bibitem[Ye and Berkelbach(2021)Ye, and Berkelbach]{Ye2021SRScreening}
Ye,~H.-Z.; Berkelbach,~T.~C. Tight Distance-Dependent Estimators for Screening
  Two-Center and Three-Center Short-Range Coulomb Integrals over Gaussian Basis
  Functions. \emph{J. Chem. Phys.} \textbf{2021}, \emph{155}, 124106\relax
\mciteBstWouldAddEndPuncttrue
\mciteSetBstMidEndSepPunct{\mcitedefaultmidpunct}
{\mcitedefaultendpunct}{\mcitedefaultseppunct}\relax
\EndOfBibitem
\bibitem[Son \latin{et~al.}(1999)Son, Ellison, Magnusson, MacMillan, Chen,
  Monemar, and Janz{\'e}n]{son1999photoluminescence}
Son,~N.~T.; Ellison,~A.; Magnusson,~B.; MacMillan,~M.~F.; Chen,~W.~M.;
  Monemar,~B.; Janz{\'e}n,~E. Photoluminescence and Zeeman effect in
  chromium-doped {4H} and {6H} {SiC}. \emph{J. Appl. Phys.} \textbf{1999},
  \emph{86}, 4348--4353\relax
\mciteBstWouldAddEndPuncttrue
\mciteSetBstMidEndSepPunct{\mcitedefaultmidpunct}
{\mcitedefaultendpunct}{\mcitedefaultseppunct}\relax
\EndOfBibitem
\bibitem[Baur \latin{et~al.}(1994)Baur, Maier, Kunzer, Kaufmann, and
  Schneider]{baur1994determination}
Baur,~J.; Maier,~K.; Kunzer,~M.; Kaufmann,~U.; Schneider,~J. Determination of
  the {GaN}/{AlN} band offset via the (-/0) acceptor level of iron. \emph{Appl.
  Phys. Lett.} \textbf{1994}, \emph{65}, 2211--2213\relax
\mciteBstWouldAddEndPuncttrue
\mciteSetBstMidEndSepPunct{\mcitedefaultmidpunct}
{\mcitedefaultendpunct}{\mcitedefaultseppunct}\relax
\EndOfBibitem
\end{mcitethebibliography}
\end{document}